# Oxygen Penetration and Transport Kinetics in $Al_{1-x}Sc_xN$ Thin Films

*AUTHOR NAMES Yinuo Zhang,* [1] *Giovanni Esteves,*[3] *Craig Moe,*[4] *Jamie Ford,*[5] *and Roy H. Olsson, III* [1,]* *and Eric A. Stach* [2,]*

AUTHOR ADDRESS

1. Department of Electrical and Systems Engineering, University of Pennsylvania, Philadelphia, PA, USA 19104
2. Department of Materials Science and Engineering, University of Pennsylvania, Philadelphia, PA, USA 19104
3. Microsystems Engineering, Science and Applications (MESA) Center, Sandia National Laboratories, Albuquerque, NM, USA 87185
4. Akoustis Technologies, Inc., Huntersville, NC 28078, USA
5. Singh Center for Nanotechnology, University of Pennsylvania, Philadelphia, PA, USA 19104

* Corresponding Authors: stach@engineering.upenn.edu, rolsson@engineering.upenn.edu

# Abstract:

Oxidation can influence the chemical stability and functionality of AlScN-based devices, but its dependence on growth and microstructure remains insufficiently understood. Here, $Al_{1-x}Sc_xN$ films grown by metal organic chemical vapor deposition and co-sputtering are compared using secondary ion mass spectrometry after air exposure at room temperature and after annealing at 373 to 773 K. The film deposited by metal organic chemical vapor exhibits little change in characteristic penetration depth over several months, with changes after annealing largely confined to the region near the surface. In contrast, sputtered films exhibit more pronounced subsurface oxygen diffusion with exposure time and annealing temperature, consistent with a contribution from grain boundary transport. Utilizing a Harrison diffusion kinetics analysis, we find diffusion coefficients of approximately $10^{-17}$ to $10^{-15}$ $cm^2/s$ and activation energies of 0.04 to 0.11 eV. Films with higher Sc contents exhibit larger diffusivities. At similar Sc contents, a film grown on Pt (111) also exhibits larger values than one from on GaN (002), although composition, thickness, and microstructural contributions remain coupled. These findings highlight the importance of growth conditions and microstructure in evaluating oxygen diffusion and the environmental stability of AlScN thin films. Furthermore, the result also suggests that protective capping layers is particularly important for ultrathin $Al_{1-x}Sc_xN$ devices especially during thermal processing or under air exposure.

# 1.Introduction

Sc-alloyed AlN ($Al_{1-x}Sc_xN$) has emerged as an important class of wurtzite ferroelectric owing to its large polarization, robust ferroelectricity at reduced thicknesses, and compatibility with established nitride processing.[1-3] Considerable efforts have therefore been devoted to controlling its coercive field ($E_C$), leakage current, and polarization through compositional, interfacial, and defect engineering.[4, 5] Besides its recent development in ferroelectricity, $Al_{1-x}Sc_xN$ has demonstrated considerable success in radio-frequency (RF) acoustic resonators and filters, enabled by its enhanced piezoelectric response and electromechanical coupling.[6, 7] In contrast to these rapidly advancing electrical and device level studies, the chemical stability of $Al_{1-x}Sc_xN$ has received considerably less attention. $Al_{1-x}Sc_xN$ readily oxidizes upon exposure to atmosphere,[8] yet the mechanisms governing oxygen (O) incorporation and transport remain unclear. Some previous studies have suggested that oxidation of $Al_{1-x}Sc_xN$ can exhibit self-limiting behavior,[9, 10] implying that the formation of the surface oxide can act as a kinetic barrier to continued O transport. However, how these kinetics depend on the underlying $Al_{1-x}Sc_xN$ microstructure remains largely unexplored. In particular, changes in growth method, Sc concentration, and microstructural characteristics may alter the pathways and energetics of O transport. Establishing the relationship between these microstructure features and oxidation behavior is therefore essential for understanding the mechanisms governing O transport in $Al_{1-x}Sc_xN$ and, ultimately, its reliability under conditions that promote oxidation, such as elevated temperatures or prolonged exposure to air without a protective capping layer.

Physical vapor deposition (PVD) has been widely employed for the synthesis of $Al_{1-x}Sc_xN$ thin films because of its high deposition rate, compositional tunability, and compatibility with established semiconductor processing. Both pulsed direct current (DC) and RF reactive sputtering have been demonstrated to produce highly textured $Al_{1-x}Sc_xN$ films for commercially relevant applications, ranging from piezoelectric acoustic resonators and RF filters to ferroelectric capacitors and diodes.[11-13] During sputter deposition, the energetic flux of incident species and the resulting surface kinetics strongly influence nucleation, grain growth, and the resulting film microstructure. Consequently, sputtered $Al_{1-x}Sc_xN$ films commonly exhibit columnar crystalline microstructures containing grain boundaries (GBs), whose density and morphology depend strongly on the deposition conditions and growth template.[14, 15] These GBs may provide preferential pathways for oxygen incorporation and transport, thereby coupling the growth dependent microstructure of $Al_{1-x}Sc_xN$ to its oxidation behavior.[16] Metal organic chemical vapor deposition (MOCVD) provides an alternative route to the formation of single crystal, epitaxial $Al_{1-x}Sc_xN$ with microstructural characteristics that differ from those of sputtered films. Comparing films grown by these methods therefore provides an opportunity to investigate any correlations between growth-dependent microstructure and oxygen penetration.[17, 18] This microstructural contrast provides an opportunity to distinguish O transport along GBs from oxygen incorporation through the crystalline lattice. A systematic comparison of the oxidation behavior of $Al_{1-x}Sc_xN$ grown by PVD and MOCVD can therefore show how differences in microstructure influence oxygen transport, with implications for the long-term stability of $Al_{1-x}Sc_xN$ in acoustic devices.

For $Al_{1-x}Sc_xN$ films with comparable Sc concentrations and thicknesses, the choice of growth template can strongly influence the resulting microstructure. Lattice mismatch between the film and the underlying template can modify stress relaxation during growth, which may affect the crystallographic orientation and grain structure of the film.[19, 20] Since the grain boundary area per unit volume generally increases with decreasing grain size, changes in grain structure may alter the density of pathways available for O transport.[21] The growth template may therefore play an important role in controlling O diffusion through its influence on the $Al_{1-x}Sc_xN$ microstructure. In addition to microstructure, Sc concentration may independently influence oxidation behavior. Although increasing the Sc concentration is widely used to reduce the $E_C$ and increase the piezoelectric coefficient $Al_{1-x}Sc_xN$,[22, 23] the stronger affinity of Sc for O compared with Al may also increase the susceptibility of the material to O incorporation and oxidation.[24] Understanding how growth template and Sc concentration influence O transport is therefore important for establishing processing strategies that balance functional properties with chemical stability.

Therefore, in this work, O diffusion in $Al_{1-x}Sc_xN$ is systematically investigated using secondary ion mass spectrometry (SIMS), with emphasis on the effects of growth method, microstructure, and Sc concentration. $Al_{1-x}Sc_xN$ films with approximately 30% Sc grown by MOCVD and PVD are first compared to investigate the influence of grain boundaries on O transport. PVD-grown films with similar Sc concentrations on GaN and Pt (111) templates are further compared to examine how the growth template and the resulting microstructure affect oxygen diffusion. GaN and wurtzite $Al_{1-x}Sc_xN$ share the same hexagonal crystal structure, whereas Pt has a face centered cubic (FCC) structure that normally deposits into a (111)-orientation. GaN also has a smaller lattice mismatch with $Al_{1-x}Sc_xN$ than Pt (111), providing a more closely matched template for film growth. In addition, Gharavi *et al*. reported compressive stress in AlScN films grown on Pt (111), which may influence film texture and grain structure.[20] In addition, films with different Sc concentrations are investigated to determine the influence of alloy composition on oxidation behavior. Thermal treatments at different temperatures and durations are used to evaluate the evolution of surface oxidation and the characteristic oxygen diffusion depth across these samples. Finally, the oxidation profiles are analyzed using a grain-boundary transport approximation to obtain diffusion coefficients and characterize their temperature dependence.

# 2. Experimental Methods

## 2.1 Film Growth

$Al_{1-x}Sc_xN$ films were deposited by PVD and MOCVD on 6-inch wafers. For the PVD samples, approximately 200 nm thick ~39 % Sc AlScN films were deposited on 6-inch Pt (111)/sapphire and GaN/sapphire substrates under identical growth conditions, using an $N_2$ flow rate of 30 standard cubic centimeters per minute (sccm), with Al and Sc target power densities of 11.4 and 8.9 W $cm^{-2}$, respectively. The chamber pressure during deposition was maintained between $8.0 \times 10^{-4}$ and $8.3 \times 10^{-4}$ mbar. Following $Al_{1-x}Sc_xN$ deposition, an Al capping layer was deposited in situ without breaking vacuum to minimize exposure of the $Al_{1-x}Sc_xN$ surface to ambient oxygen by an in-situ process as reported. [5, 25] Pt film was deposited as previously reported.[26]

A second set of approximately 80 nm thick $Al_{0.69}Sc_{0.31}N$ films were deposited by PVD on 6 inch GaN/sapphire substrates. For these films, the Al and Sc target power densities were 12.7 and 5.1 W $cm^{-2}$, respectively, while the $N_2$ flow rate was maintained at 30 sccm. An Al capping layer was subsequently deposited in situ using the same procedure described above.

For comparison, approximately 80 nm thick $Al_{0.7}Sc_{0.3}N$ films were grown by MOCVD on a 560 nm template of $Al_{0.2}Ga_{0.8}N$ and AlN on a Si <111> substrate. The film was deposited at a growth pressure of 60 mbar and an AlScN deposition temperature of 875 °C, using a proprietary Sc metalorganic source along with trimethylaluminum (TMAl) and trimethylgallium (TMGa). The film was capped with a 9 nm $Al_{0.2}Ga_{0.8}N$ cap to prevent exposure to atmosphere prior to the start of the experiment, with the entire film stack (AlN, AlGaN, AlScN and cap) deposited without breaking vacuum. Further details on the MOCVD growth of AlScN can be found in previous study.[27]

The Sc concentration was controlled by adjusting the DC power applied to the Sc target during co-sputtering. The Sc concentration in the films was determined by energy-dispersive X-ray spectroscopy (EDS), using reference films with known Sc concentrations measured by Rutherford backscattering spectrometry (RBS) for calibration.[2]

## 2.2 Material Characterization

The structural properties of the films were characterized using X-ray reflectivity (XRR) and X-ray diffraction (XRD). Film thicknesses were extracted by fitting the XRR profiles as well as scanning electron microscopy (SEM) high-resolution image, while crystallographic texture and preferred orientation were assessed from XRD θ-2θ scans. The average crystallite size was estimated to use the Debye-Scherrer equation with a shape factor of 0.9 and the full width at half maximum (FWHM) of the AlN 002 diffraction peak, which was extracted using peak fitting. A Ge double-bounce monochromator was employed to improve angular resolution. Instrumental and microstrain broadening were not deconvoluted, so the crystallite sizes represent estimates. Rocking curve (RC) measurements of the $Al_{1-x}Sc_xN$ (0002) reflection were also performed to evaluate the out-of-plane crystalline alignment of the films.

Atomic force microscopy (AFM) was performed in Alternating Current (AC) tapping mode to characterize the surface morphology and visualize the grains and GBs. The cantilever resonance frequency was automatically tuned to approximately 296 kHz. The drive amplitude, integral gain, and amplitude setpoint were set to 22.44 mV, 16.19, and 376.53 mV, respectively.

Secondary ion mass spectrometry (SIMS) experiments were performed using an IntlVac NanoQuest 1 ion mill. The entire sample surface was progressively etched using an Ar plasma operated at a power of 150 W. Secondary ion signals corresponding to O, Al, and Sc were collected as a function of etching time to obtain compositional depth profiles through the $Al_{1-x}Sc_xN$ films. The SIMS depth scale was calibrated separately for each sample by dividing the independently measured AlScN film thickness by the time required to sputter through the AlScN layer. In the representative Al/AlScN/Pt profile shown in Figure S1, the Sc peak marks the approximate Al/AlScN interface, while the onset of a sustained increase in the Pt signal marks the approximate AlScN/Pt interface. The resulting average sputter rate was used to convert sputtering time to depth within the AlScN layer. Because oxygen transport in $Al_{1-x}Sc_xN$ involves coupled surface oxidation and inward transport rather than a simple Fickian diffusion process, we define $I_o = I_e - I_{bg}$ which is the experimental signal ($I_e$) subtracted by the background signal ($I_{bg}$). A normalized O signal — $I_{norm} = \frac{I_O}{I_{e,max} - I_{bg}}$, where ($I_{e,max}$) is the maximum experimentally observed intensity — is used to compare the diffusion depth of each sample subjected to room temperature (RT). A characteristic oxygen penetration depth, $d_0$, was then defined as the depth at which $I_{norm}$ decreased to $\frac{1}{e}$.[28, 29] To compare the magnitudes of the signal from each sample, the oxygen signal was divided by the exposed sample area $A$, the area-normalized oxygen signal $\frac{I_O}{A}$ , which is the oxygen signal divided by sample area.

To account for background oxygen and oxygen incorporated during film growth, capped $Al_{1-x}Sc_xN$ samples were used as reference controls. Each reference sample consisted of an AlScN film covered with a capping layer to limit exposure to ambient oxygen. For co-sputtering films, 50 nm Al was selected as the capping layer as previous study reported.[5, 11] For the MOCVD film, AlGaN was selected as the capping layer using the process in Ref 27. A separate capped reference was prepared for each of the four film types to account for differences in growth conditions and material properties. The capping layer was removed by ion milling, immediately followed by in-situ measurement of the oxygen depth profile in the underlying $Al_{1-x}Sc_xN$ without removing the sample from the chamber. This profile served as a baseline for the oxygen signal originating from oxygen incorporated during growth and the measurement background. For each film, this corresponding baseline profile was then subtracted from the oxygen signal measured after air exposure or annealing. The resulting profile therefore represents the excess oxygen signal associated with surface oxidation and subsequent oxygen penetration into the $Al_{1-x}Sc_xN$ film.

# 3. Results and Discussion

## 3.1 Materials Characterization

Co-sputtered $Al_{1-X}Sc_XN$ films have been reported to exhibit a columnar grain structure, as schematically illustrated in Figure 1a. To further examine the surface grain morphology, lateral grain size, and boundary features, AFM was performed in AC tapping mode on a 200-nm-thick AlScN film deposited on GaN. The phase image (Figure 1b) reveals dark grain-like regions delineated by bright boundary features. The corresponding height and amplitude images are presented in Figure S2.

XRD θ-2θ scans were performed on each sample to examine the film orientation, as shown in Figure 1c. The PVD-grown AlScN film on GaN exhibits a strong (0002) texture, indicating preferential *c*-axis orientation normal to the substrate. For films with comparable Sc contents, the (0002) peak widths depend on the deposited surface (Figure 1d), with FWHMs of 0.11° and 0.54° for the films grown on GaN and Pt(111)/sapphire, respectively. The apparent out-of-plane crystallite sizes were estimated from the (0002) peak broadening using the Scherrer equation and are summarized in Table S1. The larger apparent crystallite size obtained for the PVD-grown film on GaN may be associated with the closer lattice parameter match between wurtzite AlScN and GaN. The smaller apparent crystallite size of the 80-nm-thick PVD film may be associated with its reduced thickness and less extensive grain growth and coarsening during deposition.

RC scans of the $Al_{1-x}Sc_xN$ (0002) reflection were performed to evaluate the out-of-plane alignment of the crystallites, as shown in Figure S3. The RC FWHM values are consistent with a pronounced *c*-axis texture in all films. Among the samples, the film grown on Pt (111) exhibits the largest RC FWHM, indicating a broader distribution of *c*-axis orientations than those of the films grown on GaN. This difference can be associated with substrate-dependent nucleation and growth, potentially influenced by lattice mismatch between the film and growth template. Additionally, XRR and cross-section SEM images were performed to measure the film thickness (Figure S4 and S5).

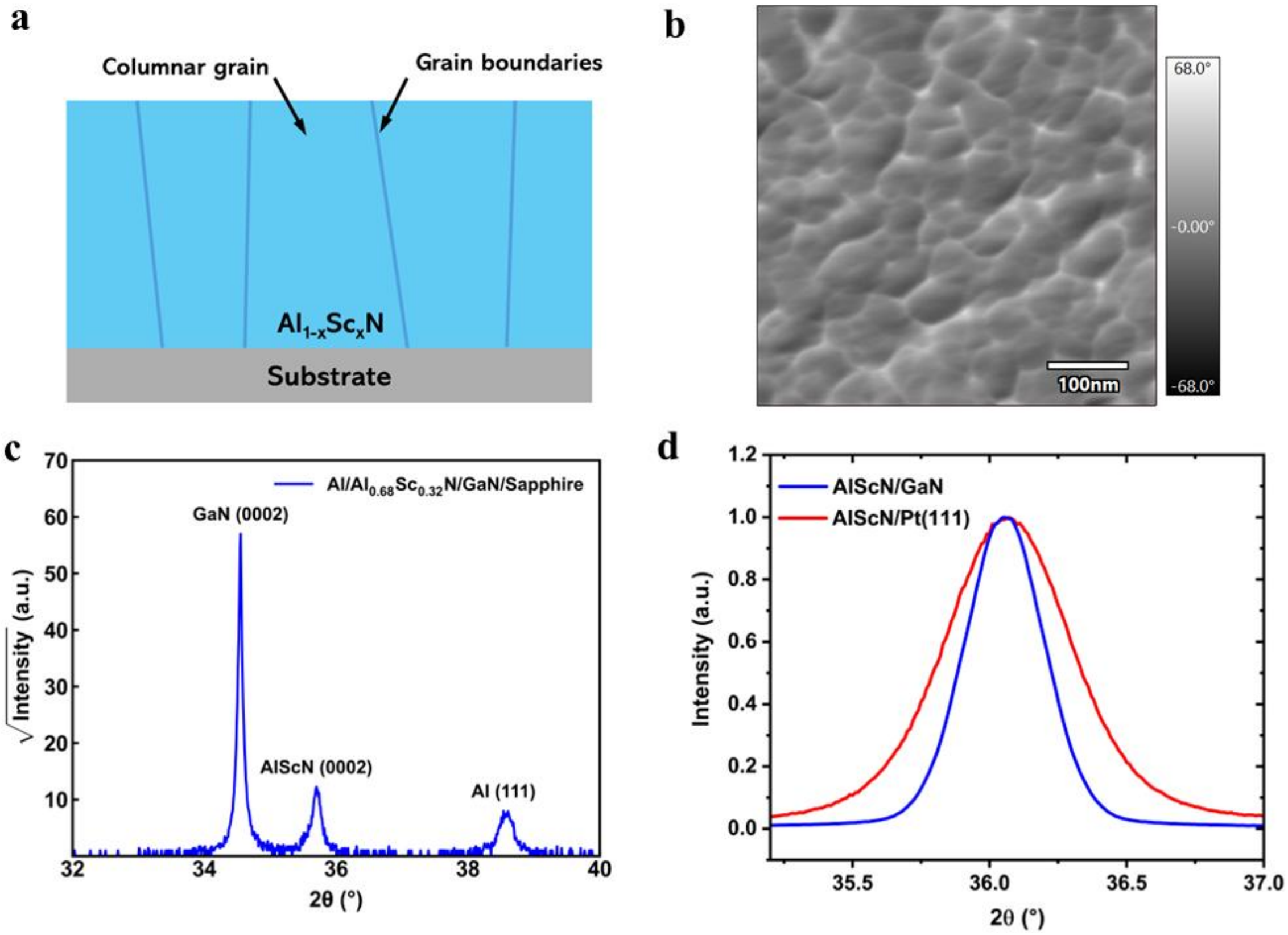

**Figure 1.** (a). cross-sectional schematic of $Al_{1-X}Sc_XN$ with columnar grain and GBs. (b) AFM phase image of $Al_{0.62}Sc_{0.38}N$/GaN/sapphire acquired immediately after the etching step used to remove the capping layer, showing distinct grains and GBs. (c) θ-2θ scan of $Al_{0.62}Sc_{0.38}N$/GaN/sapphire with GaN (0002), $Al_{1-x}Sc_xN$ (0002), Al (111) reflections; (d) θ-2θ scan (0002) reflection of $Al_{0.62}Sc_{0.38}N$/GaN/sapphire and $Al_{0.61}Sc_{0.39}N$/Pt (111)/sapphire FWHMs, indicating the difference of grain sizes.

## 3.2 SIMS Analysis

### 3.2.1 Oxygen transport behavior under room temperature

It has been reported that AlScN readily forms a surface oxide layer upon exposure to air. [30] Therefore, oxygen transport in AlScN may not be fully described by a simple Fickian diffusion model and thus may need to account for the effect of the surface oxide layer on subsequent transport. As shown in Figure 2a, the normalized oxygen profiles of the MOCVD-grown film after exposure to air for 1 hour, 1 month, and 2 months at RT exhibit very similar shapes, with no discernible shift in the $d_0$. This indicates limited additional oxygen penetration over prolonged exposure. As further shown in Figure S6a, the weak subsurface oxygen signals exhibit similar decay behavior and comparable normalized intensities for all three exposure times.

For diffusion into a semi-infinite medium with a constant diffusion coefficient and constant surface concentration, the characteristic diffusion length scales with the square root of time, $x \propto \sqrt{t}$.[31, 32] Under these assumptions, a substantial increase in penetration depth would be expected as the exposure time increases from 1 hour to several months. Instead, both the characteristic penetration depth and the deeper normalized oxygen profiles remain nearly unchanged. Although the earliest measurement already includes oxidation occurring during the first hour, the limited subsequent evolution suggests that further oxygen penetration is strongly restricted. More-Chevalier *et al*. reported that the surface oxide of ScN can limit further oxidation process.[33] This behavior is consistent with the formation of a surface oxide layer that limits oxygen transport into the underlying $Al_{1-x}Sc_xN$, resulting in apparently self-limiting oxidation at room temperature.

For the PVD-grown $Al_{0.69}Sc_{0.31}N$ film, both the $d_0$ and the profile decay behavior differ noticeably from those of the MOCVD-grown film, as shown in Figures 2b and S6b. At RT, unlike the MOCVD-grown film which exhibits little change in penetration depth, the PVD-grown AlScN on GaN shows discernible increases in characteristic oxygen penetration depth with increasing exposure time. However, this evolution does not appear to follow the simple square-root-of-time dependence described above, potentially reflecting the influence of the surface oxide formation on subsequent oxygen transport. Furthermore, the oxygen profiles after 1 and 2 months of air exposure show different decay behavior. The 1-month sample exhibits a relatively steep decay, whereas the sample exposed to air for 2 months developed a more pronounced tail extending to approximately 10 nm, as shown in Figure S6b. The emergence of this deeper tail at longer exposure times suggests that oxygen penetration continues beyond the initially oxidized near-surface region. Given the polycrystalline nature of the PVD-grown film, this behavior may reflect oxygen transport along grain boundaries, which we explore further below.

Similarly, the sputtered films with higher Sc contents (38-39%) grown on different substrates (Figures 2c and 2d) exhibit clear evolution of their normalized oxygen profiles during room-temperature exposure over periods ranging from several days to several months, whereas the MOCVD-grown film shows comparatively little change. At comparable exposure times, both higher-Sc films exhibit normalized oxygen profiles extending to greater depths than the ~31% Sc film in Figure 2b, suggesting a possible association between increased Sc content and enhanced oxygen penetration. However, the effects of Sc content cannot be separated from accompanying microstructural differences in this comparison. Furthermore, the films grown on GaN and Pt(111) exhibit distinct near-surface decay profiles. These differences may reflect substrate-dependent microstructures established during growth, including variations in grain size, crystallographic alignment, and grain-boundary structure, which could influence oxygen incorporation and subsequent transport.[28] The oxygen signal profiles across the full film thickness are shown in Figure S6c and 6d. Differences in surface roughness among these films (Table S2) may also affect local sputtering conditions and depth resolution, while composition-dependent secondary-ion yields may further influence the measured profiles.[34, 35] Furthermore, given the columnar microstructure of the films, the higher surface roughness may be associated with differences in columnar growth and potentially a more open microstructure. Such a microstructure, including column boundaries, could provide pathways for oxygen penetration, as reported in nitride thin films.[36] These effects should therefore be considered when interpreting the observed differences, particularly within the first few nanometers. In addition, Figure S7 compares the baseline oxygen profile obtained by direct sputter depth profiling of the capped $Al_{0.61}Sc_{0.39}N$/Pt(111)/sapphire sample with that measured after 3 months of uncapped air exposure at room temperature. The enhanced oxygen signal is consistent with oxygen enrichment following air exposure without the protective capping layer.

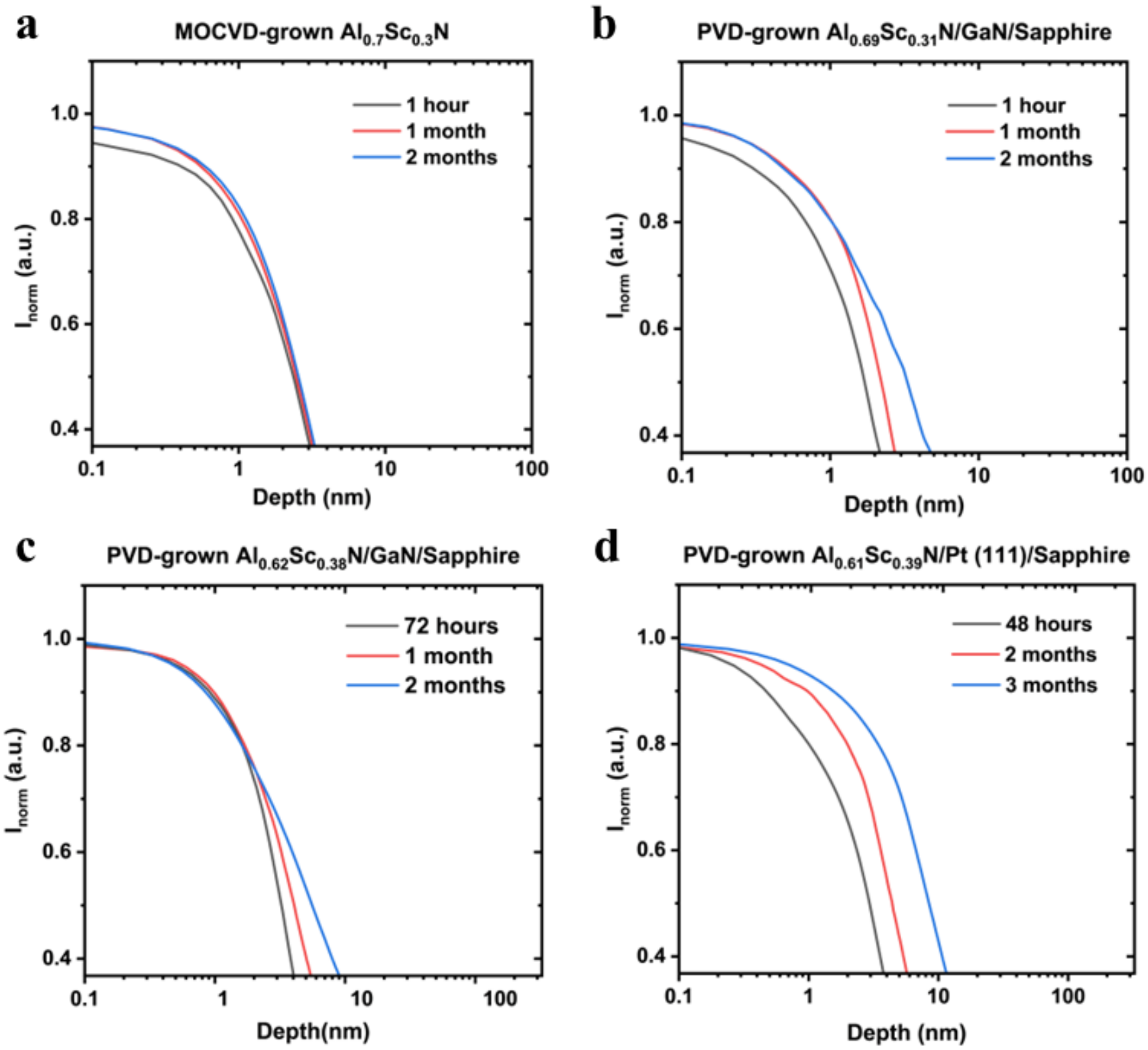

**Figure 2.** Normalized SIMS oxygen depth profiles highlighting the characteristic diffusion depths after air exposure at room temperature: (a) MOCVD-grown $Al_{0.7}Sc_{0.3}N$, (b) PVD-grown $Al_{0.69}Sc_{0.31}N$ on GaN, (c) $Al_{0.62}Sc_{0.38}N$ on GaN and (d) $Al_{0.61}Sc_{0.39}N$ on Pt(111). The characteristic diffusion depth is defined as the depth at which the normalized oxygen signal decreases to 1/e. Exposure durations are indicated in the legends.

### 3.2.2 Oxygen transport behavior at elevated temperatures

The MOCVD-grown $Al_{0.7}Sc_{0.3}N$ film was annealed at 373, 573, and 773 K for 48 h. As shown in Figure 3a, the O SIMS signal within the first few nanometers increases with annealing temperature, whereas the profiles largely overlap at depths greater than approximately 10 nm. This suggests that the temperature-dependent changes are primarily confined to the near-surface region, with no clearly resolved increase in the subsurface O signal. In contrast, the PVD-grown $Al_{0.69}Sc_{0.31}N$ film exhibits a higher near-surface oxygen signal and more pronounced temperature-dependent changes in the depth profiles (Figure 3b). In particular, the deeper portion of the profile becomes more prominent at higher temperatures. Li *et al*. reported oxygen at grain boundaries within sputtered AlScN films containing small grains and a high fraction of grain boundaries.[9] Given the similar Sc contents of these films, this contrast is consistent with a contribution from microstructural differences, including grain-boundary-mediated oxygen transport in the PVD-grown film. Comparisons at fixed temperatures and different annealing durations (Figure S8a and S8b) further show relatively little evolution of the MOCVD-grown film profiles, whereas those of the PVD-grown film exhibit greater time dependence, consistent with the behavior observed at room temperature.

In addition to microstructural differences, film polarity may also influence the interaction of $Al_{1-x}Sc_xN$ with oxygen-containing species. The MOCVD-grown film is metal-polar, whereas the PVD-grown films are N-polar. Previous studies on AlN have reported polarity-dependent surface reactivity and suggested that N-polar surfaces are more susceptible to oxidation in atmospheric moisture than Al-polar surfaces.[37, 38] Therefore, the difference in polarity may contribute to the greater oxygen incorporation observed in the PVD-grown films. However, because polarity, growth method, and microstructure vary simultaneously among the samples, their individual contributions cannot be separated in the present study.

The time dependence was further examined using PVD-grown $Al_{0.69}Sc_{0.31}N$ films on Pt (111)/sapphire annealed at 773 K for 4, 24, and 96 h (Figure 3c and Figure S9a). The near-surface oxygen signals are comparable after 4 and 24 h but increase substantially after 96 h. Meanwhile, the deeper oxygen signal increases with annealing duration, producing a more pronounced tail. Additional temperature-dependent profiles of $Al_{0.62}Sc_{0.38}N$ films are presented in Figure S9b. Comparisons between $Al_{0.69}Sc_{0.31}N$ and $Al_{0.62}Sc_{0.38}N$ films (Figures S10a) show a higher near-surface oxygen signal in the higher Sc incorporation thin film. The roles of composition and growth conditions in oxygen incorporation have also been examined by Gallardo-Mödinger *et al*., who investigated the effects of Sc content and growth temperature on surface oxidation and oxygen incorporation in MBE-grown AlScN films.[39] In this work, a composition-related contribution is reasonable, although differences in film thickness, microstructure, and SIMS matrix effects prevent the signal difference from being attributed solely to Sc content.

The influence of the growth template was examined by comparing $Al_{0.61}Sc_{0.39}N$/Pt(111)/sapphire and $Al_{0.62}Sc_{0.38}N$/GaN/sapphire after annealing at 773 K for 24 h (Figure 3d and S10b). Despite their similar Sc contents, the film with a Pt (111) template exhibits a broader oxygen depth profile and a higher signal at greater depths. Navickas *et al*. compared $La_{0.8}Sr_{0.2}MnO_3$ films grown on $LaAlO_3$ and SrTiO3 substrates and identified fast oxygen diffusion along threading dislocations associated with strain relaxation in films grown on $LaAlO_3$.[40] In the present AlScN films, the observed profile differences may similarly reflect template-dependent microstructural variations, including differences in grain size, crystallographic texture, and the associated GB density.

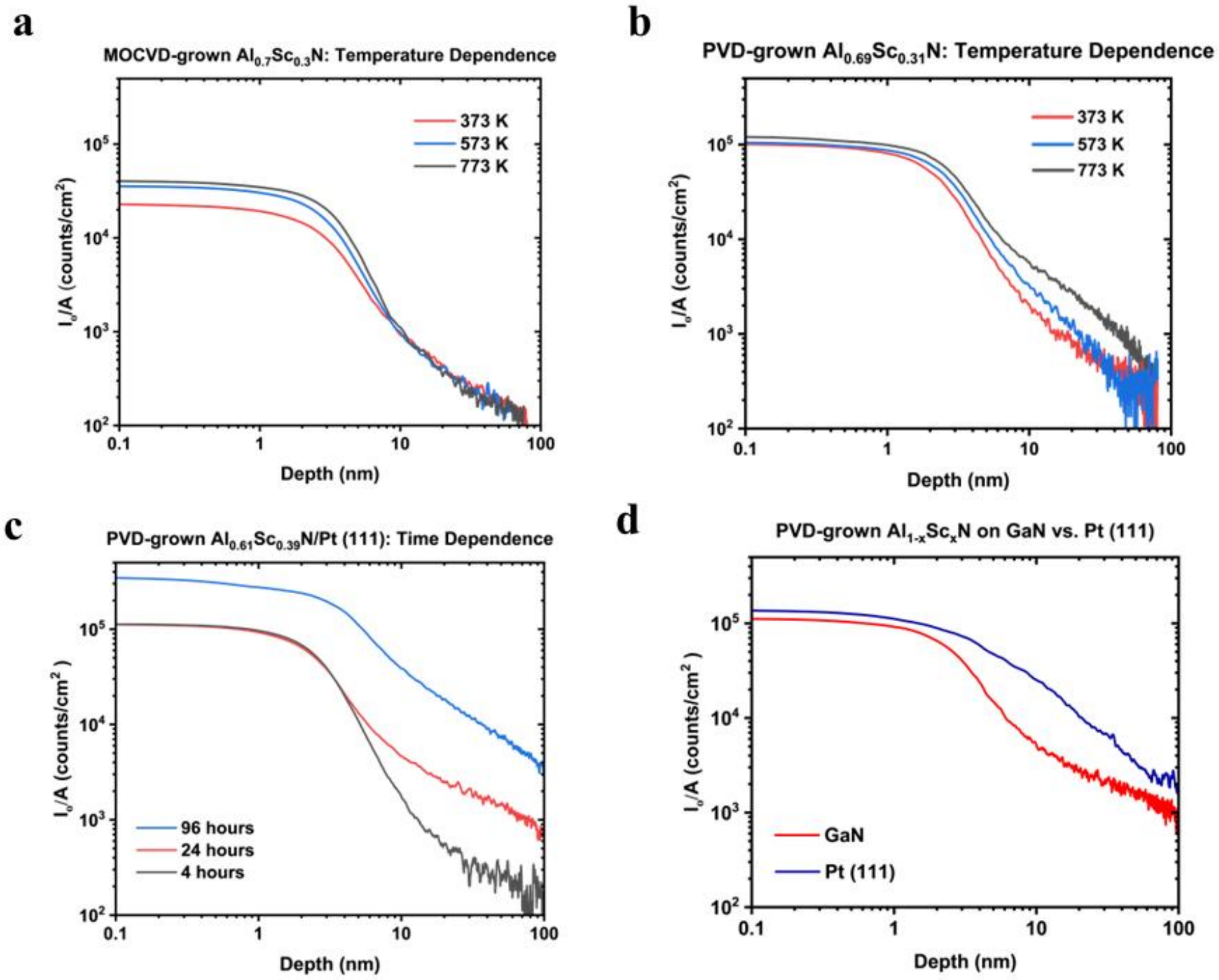

**Figure 3.** SIMS oxygen depth profiles of AlScN films after annealing at elevated temperatures. Temperature dependence of the profiles for (a) MOCVD-grown $Al_{0.7}Sc_{0.3}N$ and (b) PVD-grown $Al_{0.69}Sc_{0.31}N$ films annealed at 373, 573, and 773 K for 48 h. (c) Annealing-time dependence of the profiles for PVD-grown $Al_{0.69}Sc_{0.31}N$/Pt(111)/sapphire films annealed at 773 K for 4, 24, and 96 h. (d) Comparison of PVD-grown $Al_{0.61}Sc_{0.39}N$/Pt(111)/sapphire and $Al_{0.62}Sc_{0.38}N$/GaN/sapphire films after annealing at 773 K for 24 at first 100 nm.

### 3.2.3 Oxygen Transport in grain boundaries and Harrison Diffusion Kinetics

Harrison’s classification provides a framework for describing diffusion kinetics in polycrystalline materials.[41] As illustrated in Figure S11, three regimes are distinguished according to the relative magnitudes of the lattice diffusion length, grain size, and grain boundary width. In the Type-A regime, the lattice diffusion length greatly exceeds the grain size, causing diffusion fields from neighboring grain boundaries to overlap. Consequently, the contributions of lattice and grain boundary diffusion cannot be resolved separately, and transport is described by an effective bulk diffusion coefficient. This regime is typically favored at high temperatures and long diffusion times. In the Type-B regime, the lattice diffusion length is much greater than the grain boundary width but much smaller than the grain size. Diffusion along grain boundaries is accompanied by transport into the adjacent grain interiors, while neighboring diffusion fields remain spatially separated. In the Type-C regime, the lattice diffusion length is much smaller than the grain boundary width, and transport into the grain interiors is negligible. Oxygen transport therefore occurs predominantly along grain boundaries. Type-C kinetics are generally favored by low temperatures and short diffusion times. Applying Harrison’s framework to oxygen transport in polycrystalline $Al_{1-x}Sc_xN$ requires consideration of concurrent oxidation. Oxygen incorporation can lead to the formation of Sc-O and Al-O bonds, coupling oxygen transport to chemical reactions and the evolution of the oxidized region. The surface oxide layer may also restrict further oxygen ingress and modify the oxygen supply to the underlying film. Consequently, a diffusion-only model cannot fully describe the coupled oxidation-diffusion process.

In this work, oxygen transport along grain boundaries is analyzed using a simplified Type-C approximation, in which lateral diffusion from the grain boundaries into the adjacent grain interiors is assumed to be negligible (Figure 4a). The limited evolution of the subsurface oxygen signal in the MOCVD-grown film provides indirect motivation for this approximation but does not independently establish the lattice diffusivity of the PVD-grown films.

The oxygen depth profiles were analyzed by plotting the natural logarithm of the oxygen secondary-ion intensity, ln I, against the square of the depth, $x^2$, and fitting the approximately linear portion of each profile tail by linear regression. Under the adopted approximation, the apparent grain-boundary diffusion coefficient is estimated from the fitted slope as

$$D_{gb} = \frac{1}{4t|k|} \tag{1}$$

Where $t\ (s)$ is the annealing time and $k$ ($nm^{-2}$) is the linear slope.

Figure 4b shows the analysis of $Al_{0.62}Sc_{0.38}N$/GaN/sapphire annealed at 573 K for different durations. The selected tail regions exhibit an approximately linear relationship between $\ln(I_o)$ and $x^2$. The magnitude of the fitted slope decreases with increasing annealing duration, consistent with progressive broadening of the oxygen depth profiles. Similarly, Figure 4c shows the evolution of the fitted slope for $Al_{0.61}Sc_{0.39}N$/Pt(111)/Sapphire, which becomes progressively shallower with increasing annealing temperature and prolonged annealing duration.

The fits for $Al_{0.62}Sc_{0.38}N$/GaN/Sapphire and $Al_{0.61}Sc_{0.39}N$/Pt(111)/Sapphire are shown in Figure 4d. During annealing at 773K for 24 hours, the film grown on Pt (111) exhibits a smaller slope magnitude, corresponding to a larger $D_{gb}$ within the same model. Given the similar Sc contents, this difference suggests that template-dependent microstructures may influence oxygen transport. Differences in residual stress and defect density associated with lattice mismatch and strain relaxation may contribute to this behavior.[40, 42] Compared to GaN, Pt (111) can generate higher in-plane compressive stress and may have more threading dislocations in the film due to the higher lattice mismatch with $Al_{0.61}Sc_{0.39}N$, which could potentially be the cause of the observed differences in oxygen transport rates.[20, 43] Furthermore, the smaller grain size (Table S1) of the $Al_{0.61}Sc_{0.39}N$ film could provide a greater density of transport pathways, promoting the oxygen transport in this temperature regime. The corresponding analysis of $Al_{0.69}Sc_{0.31}N$/GaN/Sapphire is provided in Figure S12.

To evaluate the magnitude and temperature dependence of grain boundary oxygen transport ($D_{gb}$) we extracted this by fitting a straight line from the SIMS tail slopes for each temperature: 373, 573, and 773 K (Table S3, S4 and S5). As summarized in Figure 4e, all PVD-grown samples exhibit increasing $D_{gb}$ with annealing temperature. The films with higher Sc content exhibit larger $D_{gb}$ than the $Al_{0.69}Sc_{0.31}N$/GaN/Sapphire sample over the investigated temperature range. These differences may reflect the combined effects of composition and microstructure. Previous microscopy studies have identified Sc enrichment at selected high energy grain boundaries in $Al_{1-x}Sc_xN$,[44] while Hard X-ray Photoelectron Spectroscopy (HAXPES) measurements indicate preferential oxidation involving Sc-related sites.[8] Together, these observations suggest that local Sc enrichment could influence oxygen incorporation and chemical interactions at grain boundaries. However, they do not independently establish enhanced oxygen mobility, and the observed diffusivity differences cannot be attributed solely to Sc content.

To further characterize the temperature sensitivity of oxygen transport, activation energies $Q_{gb}$ were extracted from the temperature dependence of the $D_{gb}$ using the Arrhenius relationship.[45, 46]

$$D_{gb} = D_{gb_o} \cdot \exp(-\frac{Q_{gb}}{k_B T}) \tag{2}$$

or equivalently,

$$ln(D_{gb}) = -\frac{Q_{gb}}{k_B T} + \ln(D_{gb_o}) \tag{3}$$

Where $k_B$ is the Boltzmann constant ($8.617 \times 10^{-5}$ eV· $K^{-1}$) and $D_{gb_o}$ represents the pre-exponential factor (Table S6).

We determine the $Q_{gb}$ to be approximately 0.04, 0.06, and 0.11 eV for $Al_{0.69}Sc_{0.31}N$/GaN/Sapphire, $Al_{0.62}Sc_{0.38}N$/GaN/Sapphire, and $Al_{0.61}Sc_{0.39}N$/Pt(111)/Sapphire, respectively, as shown in Table 1. These values describe relatively weak temperature dependence over the range investigated. The $Al_{0.61}Sc_{0.39}N$/Pt(111)/Sapphire exhibits the highest $Q_{gb}$ , suggesting a slightly higher temperature dependence of oxygen diffusion at this temperature scale. The larger diffusivity of this sample (despite its higher temperature dependence) is balanced by a larger fitted pre-exponential factor, implying that diffusivity differences should be interpreted through both Arrhenius parameters. Given the limited number of temperatures and the approximate transport model, the fitted activation energies can only characterize the experimental temperature scale measured.

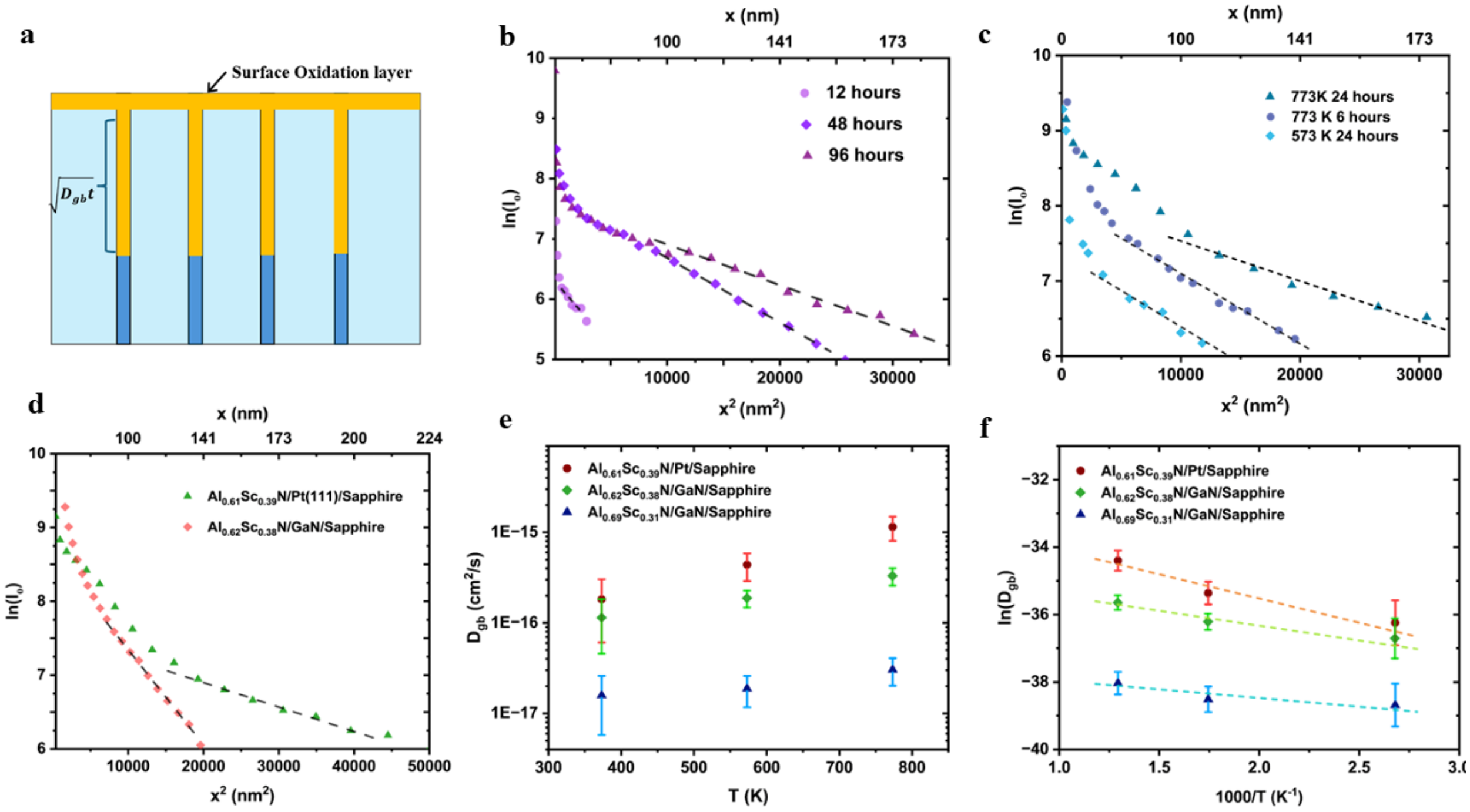

**Figure 4.** GB dominated oxygen transport in $Al_{1-x}Sc_xN$ thin films. (a) Schematic illustrating oxygen penetration along grain boundaries beneath a surface oxide layer, with a penetration depth $\sqrt{D_{gb} \cdot t}$ (b,c) Representative oxygen SIMS profiles plotted as $\ln(I_o)$ versus squared depth, $x^2$, showing the effects of (b) annealing duration (under 573 K) and (c) annealing temperature and duration. (d) Comparison of oxygen profiles in $Al_{0.61}Sc_{0.39}N$/Pt(111)/Sapphire and $Al_{0.62}Sc_{0.38}N$/GaN/Sapphire films. (e) Temperature dependence of the apparent GB diffusion coefficients extracted from the profile tails. (f) Corresponding Arrhenius plots of $D_{gb}$ versus (1000/T). Dashed lines in (b-d) indicate linear fits to the selected tail regions; those in (f) represent Arrhenius fits.

| Sample | $Al_{0.69}Sc_{0.31}N$/GaN/sapphire | $Al_{0.62}Sc_{0.38}N$/GaN/sapphire | $Al_{0.61}Sc_{0.39}N$/Pt(111)/sapphire |
| --- | --- | --- | --- |
| **$Q_{gb}$ (eV)** | 0.04 | 0.06 | 0.11 |

**Table 1.** Summary of $Q_{gb}$ of PVD-grown film

# 4. Summary

This study investigated oxygen diffusion in MOCVD- and PVD-grown $Al_{1-x}Sc_xN$ films as a function of exposure times in air, annealing temperatures and durations, Sc alloying , and growth templates. At room temperature, the MOCVD-grown film exhibited little change in $d_0$ over several months, indicating limited additional penetration following initial air exposure. After annealing at 373 to 773 K, temperature-dependent changes in its oxygen SIMS signal remained largely confined to the near-surface region. In contrast, the PVD-grown films exhibited more pronounced time- and temperature-dependent oxygen penetration, consistent with an important contribution from GB dominated transport. Within the PVD-grown samples, the higher-Sc films exhibited $D_{gb}$ larger than the lower-Sc film. Among films with similar Sc contents, the Pt (111)-templated film also exhibited larger apparent diffusivities than its GaN-templated counterpart, suggesting a contribution from template-dependent microstructure. This sample also exhibits a broader (0002) rocking curve (2.6° versus <1° for the other films), consistent with a larger spread in out-of-plane orientation. Its deeper oxygen penetration may therefore reflect differences in the grain boundary network in addition to differences in grain size.[47] Furthermore, Yin *et al.* reported that compressive strain can facilitate oxygen migration in oxide thin films. [48] The lattice mismatch between Pt (111) and c-axis oriented $Al_{1-x}Sc_xN$ may induce interfacial strain, which could also contribute to oxygen migration in the $Al_{1-x}Sc_xN$ film. Linear fitting of the SIMS profile tails under a Type-C approximation yielded $D_{gb}$, and Arrhenius analysis provided the corresponding apparent activation energies, $Q_{gb}$. These results suggest that the magnitude and temperature dependence of oxygen transport in PVD-grown AlScN may be influenced by Sc content and microstructure, although their individual contributions cannot yet be fully separated and analyzed.

To develop a more complete understanding of oxygen transport in $Al_{1-x}Sc_xN$, several directions for further investigation should be considered. First, the Type-C approximation adopted here does not systematically resolve the transition to Type-B behavior involving coupled GB and lattice diffusion.[49] Uncertainties in the bulk oxygen diffusivity, oxygen segregation factor, and effective diffusional grain boundary width limit quantitative assessment of this transition and the independent $D_{gb}$ determination of Type-B transport parameters.[41] Future studies should extend both the annealing temperature and duration ranges to examine changes in the relative contributions of GB and lattice diffusion. Complementary structural and chemical characterization would help determine whether Sc enrichment is present at grain boundaries in the as-grown films and whether annealing modifies this distribution or induces phase separation and GB evolution.[24, 50, 51] Because composition and microstructure may affect both transport kinetics and structural stability, the temperature-time conditions associated with different diffusion regimes should be evaluated separately for films with different Sc contents and growth conditions.[44] Furthermore, in this study, the films also differ in thickness, approximately 200 nm on GaN and 300 nm on Pt (111). Consequently, the observed differences cannot be attributed exclusively to the growth template, because thickness-dependent microstructural differences may also contribute. Films with the same thickness would further help distinguish composition- and template-dependent effects from thickness-related variations in microstructure and potential contributions from the AlScN/template interface.[32] Combining oxygen isotope tracer measurements with spatially resolved chemical analysis and residual-stress measurements could help constrain the relevant transport parameters and clarify the roles of composition, boundary chemistry, and stress in oxygen transport.[32]

# SUPPORTING INFORMATION

Materials and methods; additional XRR, SIMS characterization; supplementary discussion; tables summarizing structural and data analysis.

## Corresponding Author

stach@seas.upenn.edu, rolsson@seas.upenn.edu

## Author Contributions

Y.Z., E.S. and R.O. conceived the study. Y.Z. grew and characterized the film, performed SIMS experiment, conduct data analysis, E.S. and R.O. supervised her. G.E. conducted XRD and XRR experiments. C.M. grew the film by MOCVD. J.F. performed SEM imaging. All authors assisted with manuscript revisions. All authors have given approval to the final version of the manuscript.

## Funding Sources

This work was partially supported by Intel Corporation under the SRS program. This work is supported in part by Army/ARL via the Collaborative for Hierarchical Agile and Responsive Materials (CHARM) under cooperative agreement W911NF-19-2-0119. This work was carried out in part at the Singh Center for Nanotechnology, which is supported by the NSF National Nanotechnology Coordinated Infrastructure Program under Grant NNCI-2025608. Additional support to the Nanoscale Characterization facility by the NSF through the University of Pennsylvania Materials Research Science and Engineering Center (MRSEC) (DMR-2309043) is acknowledged. This article has been authored by an employee of National Technology & Engineering Solutions of Sandia, LLC under Contract No. DE-NA0003525 with the U.S. Department of Energy (DOE). The employee owns all right, title and interest in and to the article and is solely responsible for its contents. The United States Government retains and the publisher, by accepting the article for publication, acknowledges that the United States Government retains a non-exclusive, paid-up, irrevocable, world-wide license to publish or reproduce the published form of this article or allow others to do so, for United States Government purposes. The DOE will provide public access to these results of federally sponsored research in accordance with the DOE Public Access Plan https://www.energy.gov/downloads/doe-public-access-plan.

# ACKNOWLEDGEMENT

The authors acknowledge the staff of the Singh Center for Nanotechnology at the University of Pennsylvania for technical assistance and support on this study. The authors acknowledge Steven Szewczyk for his support and assistance with furnace usage.

## References:

(1) Kim, K.-H.; Han, Z.; Zhang, Y.; Musavigharavi, P.; Zheng, J.; Pradhan, D. K.; Stach, E. A.; Olsson III, R. H.; Jariwala, D. Multistate, ultrathin, back-end-of-line-compatible AlScN ferroelectric diodes. *ACS nano* **2024**, *18* (24), 15925-15934.

(2) Leblanc, C.; Cho, H.; Zhang, Y.; Song, S.; Anderson, Z.; He, Y.; Chen, C.; Rai, R. K.; Redwing, J. M.; Stach, E. A. Low-voltage ferroelectric field-effect transistors with ultrathin aluminum scandium nitride and 2D channels. *Device* **2026**, *4* (3).

(3) Fichtner, S.; Wolff, N.; Lofink, F.; Kienle, L.; Wagner, B. AlScN: A III-V semiconductor based ferroelectric. *Journal of Applied Physics* **2019**, *125* (11).

(4) Islam, M. R.; Wolff, N.; Schönweger, G.; Kreutzer, T. N.; Brown, M.; Gremmel, M.; Ollanescu-Orendi, E. S.; Straňák, P.; Kirste, L.; Brennecka, G. L. Oxygen Doping in Ferroelectric Wurtzite-type Al0. 73Sc0. 27N: Improved Leakage and Polarity Control. *Advanced Electronic Materials* **2025**, *11* (9), 2400874.

(5) Zhang, Y.; Rai, R. K.; Esteves, G.; Wang, Y.; Jariwala, D. M.; Stach, E. A.; Olsson III, R. H. Coercive Field Reduction in Ultra-Thin Al1–x Sc x N via Interfacial Engineering with a Scandium Bottom Electrode. *ACS Applied Materials & Interfaces* **2026**, *18* (38), 52519-52529.

(6) Zou, Y.; Gao, C.; Zhou, J.; Liu, Y.; Xu, Q.; Qu, Y.; Liu, W.; Soon, J. B. W.; Cai, Y.; Sun, C. Aluminum scandium nitride thin-film bulk acoustic resonators for 5G wideband applications. *Microsystems & Nanoengineering* **2022**, *8* (1), 124.

(7) Dou, W.; Zhou, C.; Qin, R.; Yang, Y.; Guo, H.; Mu, Z.; Yu, W. Super-high-frequency bulk acoustic resonators based on aluminum scandium nitride for wideband applications. *Nanomaterials* **2023**, *13* (20), 2737.

(8) Rehm, O.; Baumgarten, L.; Guido, R.; Düring, P. M.; Gloskovskii, A.; Schlueter, C.; Mikolajick, T.; Schroeder, U.; Müller, M. Long-Term Stability and Oxidation of Ferroelectric AlScN Devices: An Operando Hard X-ray Photoelectron Spectroscopy Study. *physica status solidi (RRL)–Rapid Research Letters* **2025**, *19* (3), 2400307.

(9) Li, M.; Hu, K.; Lin, H.; Felmetsger, V.; Zhu, Y. Oxidation of sputtered AlScN films exposed to the atmosphere. In *2022 IEEE International Ultrasonics Symposium (IUS)*, 2022; IEEE: pp 1-3.

(10) Korbutowicz, R.; Zakrzewski, A.; Rac-Rumijowska, O.; Stafiniak, A.; Vincze, A. Oxidation rates of aluminium nitride thin films: effect of composition of the atmosphere. *Journal of Materials Science: Materials in Electronics* **2017**, *28* (18), 13937-13949.

(11) Zhang, Y.; Smith, W. J.; Esteves, G.; Leblanc, C.; Stach, E. A.; Beechem, T. E.; Olsson, R. H. Tuning Breakdown-to-Coercive Field Ratio in Ultra-Thin Al 1–x Sc x N Films via Reactive Nitrogen Atmosphere. *IEEE Transactions on Electron Devices* **2026**.

(12) Shi, W.; Cui, D.; Hua, J.; Han, X.; Liang, Y.; Yuan, R.; Gao, X.; Yuan, H.; Su, J.; Zeng, Z. High-temperature stable AlScN-based ferroelectric diodes with large on/off and rectification ratios. *Science China Physics, Mechanics & Astronomy* **2026**, *69* (7), 277311.

(13) Matloub, R.; Artieda, A.; Sandu, C.; Milyutin, E.; Muralt, P. Electromechanical properties of Al0. 9Sc0. 1N thin films evaluated at 2.5 GHz film bulk acoustic resonators. *Applied Physics Letters* **2011**, *99* (9).

(14) Liauh, W. J.; Wu, S.; Huang, J.-L.; Lii, D.-F.; Lin, Z.-X.; Yeh, W.-K. Microstructure and piezoelectric properties of reactively sputtered highly C-axis ScxAl1-xN thin films on diamond-like carbon/Si substrate. *Surface and Coatings Technology* **2016**, *308*, 101-107.

(15) Su, J.; Fichtner, S.; Ghori, M. Z.; Wolff, N.; Islam, M. R.; Lotnyk, A.; Kaden, D.; Niekiel, F.; Kienle, L.; Wagner, B. Growth of highly c-axis oriented AlScN films on commercial substrates. *Micromachines* **2022**, *13* (5), 783.

(16) Mishin, Y.; Herzig, C.; Bernardini, J.; Gust, W. Grain boundary diffusion: fundamentals to recent developments. *International materials reviews* **1997**, *42* (4), 155-178.

(17) Wolff, N.; Schönweger, G.; Streicher, I.; Islam, M. R.; Braun, N.; Straňák, P.; Kirste, L.; Prescher, M.; Lotnyk, A.; Kohlstedt, H. Demonstration and STEM analysis of ferroelectric switching in MOCVD-grown single crystalline Al0. 85Sc0. 15N. *Advanced Physics Research* **2024**, *3* (5), 2300113.

(18) Shealy, J.; Moe, C.; Leathersich, J.; Bi, F.; Kim, D.; Patel, P.; Cheema, K.; Kochhar, A.; Mehdizadeh, E.; Winters, M. Single crystal AlScN-on-silicon XBAW RF filter technology for wide bandwidth, high frequency 5G and WiFi applications. In *2022 International Conference on Compound Semiconductor Manufacturing Technology, CS MANTECH*, 2022; pp 161-164.

(19) Kim, K. D.; Ryoo, S. K.; Yeom, M. K.; Kim, D. J.; Hwang, C. S. Influence of bottom electrodes on the ferroelectric stability of AlScN film at high temperatures. *Advanced Electronic Materials* **2026**, *12* (13), e00602.

(20) Musavigharavi, P.; Meng, A. C.; Wang, D.; Zheng, J.; Foucher, A. C.; Olsson III, R. H.; Stach, E. A. Nanoscale structural and chemical properties of ferroelectric aluminum scandium nitride thin films. *The Journal of Physical Chemistry C* **2021**, *125* (26), 14394-14400.

(21) Gong, Z.; Zhao, W.; Guan, K.; Rao, P.; Zeng, Q.; Liu, J.; Feng, Z. Influence of grain boundary and grain size on the mechanical properties of polycrystalline ceramics: grain-scale simulations. *Journal of the American Ceramic Society* **2020**, *103* (10), 5900-5913.

(22) Jung, Y.; Lee, D.; Kim, J. Recent progress in aluminum nitride for piezoelectric MEMS mirror applications: enhancements with scandium doping. *Microsystems & Nanoengineering* **2025**, *11* (1), 179.

(23) Wang, Z.; Wan, J.; Li, T.; Zhang, L.; Hua, Q. Aluminum Scandium Nitride (AlScN) for Advanced Devices: Physical Mechanisms and Emerging Applications. *Advanced Materials* **2026**, e75469.

(24) Wolff, N.; Islam, M. R.; Kirste, L.; Fichtner, S.; Lofink, F.; Žukauskaitė, A.; Kienle, L. Al1−xScxN thin films at high temperatures: Sc-dependent instability and anomalous thermal expansion. *Micromachines* **2022**, *13* (8), 1282.

(25) Zheng, J. X.; Fiagbenu, M. M. A.; Esteves, G.; Musavigharavi, P.; Gunda, A.; Jariwala, D.; Stach, E. A.; Olsson, R. H. Ferroelectric behavior of sputter deposited Al0. 72Sc0. 28N approaching 5 nm thickness. *Applied Physics Letters* **2023**, *122* (22).

(26) Acosta, S.; Tan, J.; Rai, R. K.; D’Agati, M.; Leontsev, S.; Newburger, M.; Page, M.; Stach, E. A.; Olsson, R. Strain-Modulated Multiferroic Magnetic Field Sensors Exploiting Second Harmonic Frequency Conversion. *IEEE Sensors Journal* **2026**.

(27) Moe, C. G.; Leathersich, J.; Carlstrom, D.; Bi, F.; Kim, D.; Shealy, J. B. Metal–Organic Chemical Vapor Deposition-Grown AlScN for Microelectromechanical-Based Acoustic Filter Applications. *physica status solidi (a)* **2023**, *220* (16), 2200849.

(28) Dohmen, R.; Milke, R. Diffusion in polycrystalline materials: grain boundaries, mathematical models, and experimental data. *Reviews in Mineralogy and Geochemistry* **2010**, *72* (1), 921-970.

(29) Haug, F.-J.; Morisset, A.; Wyss, P.; Lehmann, M.; Hessler-Wyser, A.; Jeangros, Q.; Ingenito, A.; Ballif, C.; Kumar, C. S.; Eswara, S. Passivating polysilicon recombination junctions for crystalline silicon solar cells. *physica status solidi (RRL)–Rapid Research Letters* **2021**, *15* (9), 2100272.

(30) Li, M.; Lin, H.; Hu, K.; Zhu, Y. Oxide overlayer formation on sputtered ScAlN film exposed to air. *Applied Physics Letters* **2022**, *121* (11).

(31) Barton, G. The mathematics of diffusion 2nd edn. *Physics Bulletin* **1975**, *26* (11), 500-501.

(32) Pobedinskas, P.; Bolsée, J.-C.; Dexters, W.; Ruttens, B.; Mortet, V.; D'Haen, J.; Manca, J. V.; Haenen, K. Thickness dependent residual stress in sputtered AlN thin films. *Thin Solid Films* **2012**, *522*, 180-185.

(33) More-Chevalier, J.; Cichoň, S.; Horák, L.; Bulíř, J.; Hubík, P.; Gedeonová, Z.; Fekete, L.; Poupon, M.; Lančok, J. Correlation between crystallization and oxidation process of ScN films exposed to air. *Applied Surface Science* **2020**, *515*, 145968.

(34) Ekar, J.; Kovac, J. Afm study of roughness development during tof-sims depth profiling of multilayers with a cs+ ion beam in a h2 atmosphere. *Langmuir* **2022**, *38* (42), 12871-12880.

(35) Ekar, J.; Panjan, P.; Drev, S.; Kovač, J. ToF-SIMS depth profiling of metal, metal oxide, and alloy multilayers in atmospheres of H2, C2H2, CO, and O2. *Journal of the American Society for Mass Spectrometry* **2022**, *33* (1), 31-44.

(36) Aschauer, E.; Wojcik, T.; Polcik, P.; Hunold, O.; Arndt, M.; Dalbauer, V.; Mayrhofer, P. H.; Felfer, P.; Riedl, H. Ultra-high oxidation resistance of nano-structured thin films. *Materials & Design* **2021**, *201*, 109499.

(37) Yoshikawa, T.; Reusch, M.; Zuerbig, V.; Cimalla, V.; Lee, K.-H.; Kurzyp, M.; Arnault, J.-C.; Nebel, C. E.; Ambacher, O.; Lebedev, V. Electrostatic self-assembly of diamond nanoparticles onto Al-and N-polar sputtered aluminum nitride surfaces. *Nanomaterials* **2016**, *6* (11), 217.

(38) Stolyarchuk, N.; Markurt, T.; Courville, A.; March, K.; Zúñiga-Pérez, J.; Vennéguès, P.; Albrecht, M. Intentional polarity conversion of AlN epitaxial layers by oxygen. *Scientific Reports* **2018**, *8* (1), 14111.

(39) Gallardo-Mödinger, V.; Georgi, F.; Wallart, X.; Florea, I.; Vennéguès, P.; Cordier, Y.; Hugues, M. Surface oxidation and oxygen incorporation in ScAlN films grown by molecular beam epitaxy. *Journal of Applied Physics* **2025**, *138* (24).

(40) Navickas, E.; Chen, Y.; Lu, Q.; Wallisch, W.; Huber, T. M.; Bernardi, J.; Stöger-Pollach, M.; Friedbacher, G.; Hutter, H.; Yildiz, B. Dislocations accelerate oxygen ion diffusion in La0. 8Sr0. 2MnO3 epitaxial thin films. *ACS nano* **2017**, *11* (11), 11475-11487.

(41) Harrison, L. Influence of dislocations on diffusion kinetics in solids with particular reference to the alkali halides. *Transactions of the Faraday Society* **1961**, *57*, 1191-1199.

(42) Kubicek, M.; Cai, Z.; Ma, W.; Yildiz, B.; Hutter, H.; Fleig, J. Tensile lattice strain accelerates oxygen surface exchange and diffusion in La1–x Sr x CoO3− δ thin films. *ACS nano* **2013**, *7* (4), 3276-3286.

(43) Streicher, I.; Leone, S.; Zhang, M.; Tlemcani, T. S.; Bah, M.; Straňák, P.; Kirste, L.; Prescher, M.; Yassine, A.; Alquier, D. Understanding interfaces in AlScN/GaN heterostructures. *Advanced Functional Materials* **2024**, *34* (39), 2403027.

(44) Sandu, C. S.; Parsapour, F.; Mertin, S.; Pashchenko, V.; Matloub, R.; LaGrange, T.; Heinz, B.; Muralt, P. Abnormal grain growth in AlScN thin films induced by complexion formation at crystallite interfaces. *physica status solidi (a)* **2019**, *216* (2), 1800569.

(45) Mehrer, H. Dependence of diffusion on temperature and pressure. *Diffusion in solids: Fundamentals, methods, materials, diffusion-controlled processes* **2007**, 127-149.

(46) Yadav, B.; Mohan Muralikrishna, G.; Vaidya, M.; Wilde, G.; Divinski, S. V. Grain boundary diffusion in compositionally complex alloys: A comprehensive review. *International Materials Reviews* **2026**, *71* (2), 129-177.

(47) König, T.; Burek, B.; Galetz, M. C. Effect of crystal orientation of AlN coatings on its high temperature oxidation in wet air. *Journal of the European Ceramic Society* **2024**, *44* (2), 841-849.

(48) Yin, Z.; Wang, J.; Wang, J.; Li, J.; Zhou, H.; Zhang, C.; Zhang, H.; Zhang, J.; Shen, F.; Hao, J. Compressive-Strain-Facilitated Fast Oxygen Migration with Reversible Topotactic Transformation in La0. 5Sr0. 5CoO x via All-Solid-State Electrolyte Gating. *ACS nano* **2022**, *16* (9), 14632-14643.

(49) Divinski, S.; Lohmann, M.; Herzig, C. Ag grain boundary diffusion and segregation in Cu: Measurements in the types B and C diffusion regimes. *Acta materialia* **2001**, *49* (2), 249-261.

(50) Deng, L.; Meng, F.; Li, J.; Ye, F.; Guo, W.; Ye, J. Effects of high-temperature thermal annealing on the crystal structure and phase separation in sputtered ScAlN thin films. *Journal of Alloys and Compounds* **2024**, *997*, 174997.

(51) Zhang, X.; Stach, E. A.; Meng, W.; Meng, A. C. Nanoscale compositional segregation in epitaxial AlScN on Si (111). *Nanoscale Horizons* **2023**, *8* (5), 674-684.

# (Supporting Information)

# Oxygen Penetration and Transport Kinetics in $Al_{1-x}Sc_xN$ Thin Films

*AUTHOR NAMES Yinuo Zhang, [1] Giovanni Esteves,[3] Craig Moe,[4] Jamie Ford,[5] and Roy H. Olsson, III [1,]* and Eric A. Stach [2,]**

AUTHOR ADDRESS

1. Department of Electrical and Systems Engineering, University of Pennsylvania, Philadelphia, PA, USA 19104

2. Department of Materials Science and Engineering, University of Pennsylvania, Philadelphia, PA, USA 19104

3. Microsystems Engineering, Science and Applications (MESA) Center, Sandia National Laboratories, Albuquerque, NM, USA 87185

4. Akoustis Technologies, Inc., Huntersville, NC 28078, USA

5. Singh Center for Nanotechnology, University of Pennsylvania, Philadelphia, PA, USA 19104

* Corresponding Authors: stach@engineering.upenn.edu, rolsson@engineering.upenn.edu

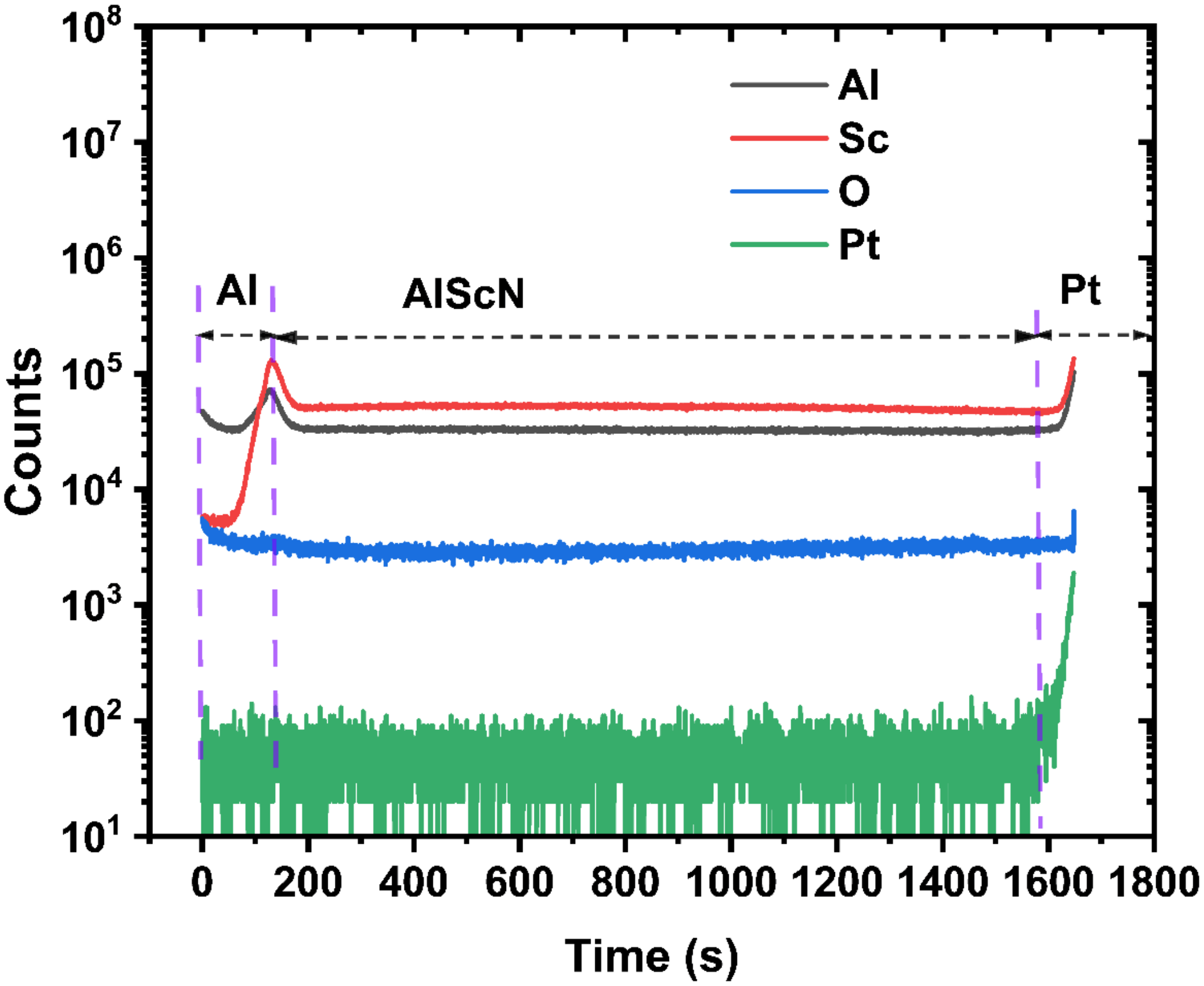

**Figure S1.** SIMS depth profiles of Al, Sc, O, and Pt as a function of sputtering time through the Al/AlScN/Pt stack. The approximate Al/AlScN interface (~135 s) is assigned to the Sc signal maximum following its sharp rise from the Al layer. Relatively constant Al and Sc signals characterize the AlScN layer. The onset of a sustained rise in the Pt signal above background marks the approximate AlScN/Pt interface (~1580 s) and entry into the Pt bottom electrode. Vertical dashed lines mark the start of sputtering and the two assigned interfaces.

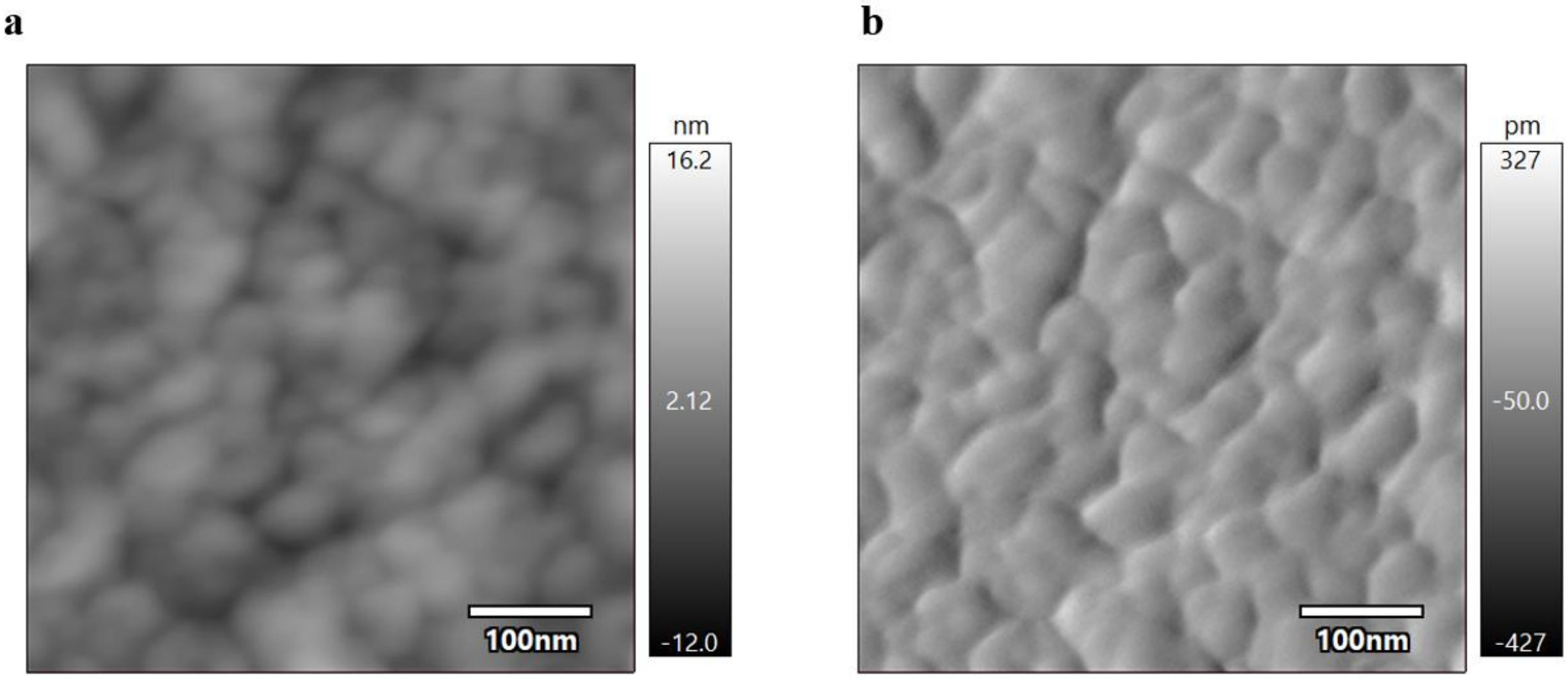

**Figure S2.** a) AFM Height image of $Al_{0.62}Sc_{0.38}N$/GaN/Sapphire; a) Amplitude image of $Al_{0.62}Sc_{0.38}N$/GaN/Sapphire

**Table S1.** Thickness and crystalline size evaluation of film grown by PVD

| **Sample/substrate** | **AlScN/GaN** | **AlScN/GaN** | **AlScN/Ti-Pt** |
| --- | --- | --- | --- |
| **Sc concentration (%)** | 38 | 31 | 39 |
| **Thickness (nm)** | 200 | 80 | 300 |
| **(0002) FWHM (º)** | 0.11 | 0.36 | 0.54 |
| **Crystalline size (nm)** | 77 | 23 | 16 |

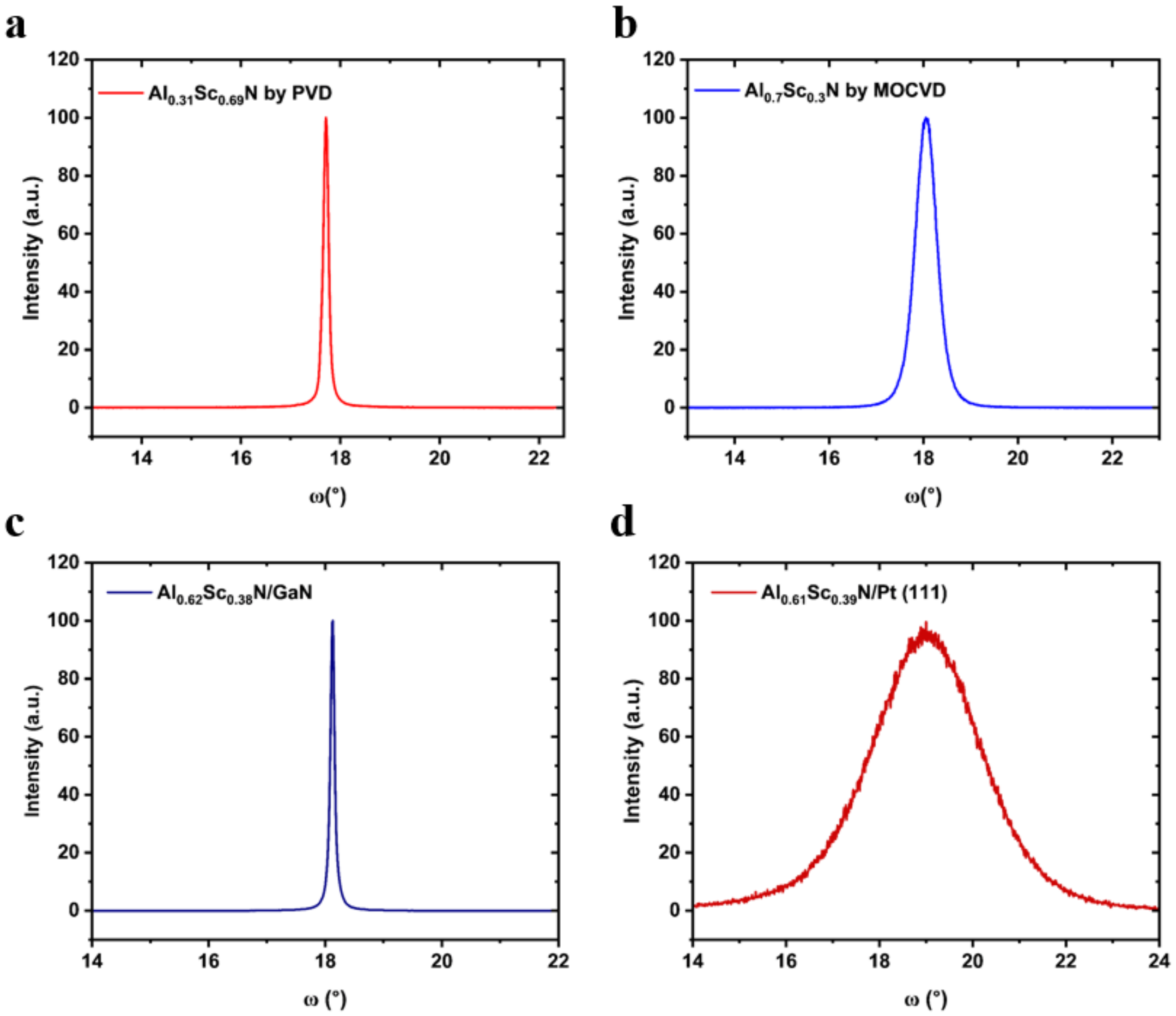

**Figure S3.** RC curve scan of (0002) $Al_{1-x}Sc_xN$ of each sample. a) $Al_{0.69}Sc_{0.31}N$/GaN/Sapphire with FWHM 0.14º. b) $Al_{0.7}Sc_{0.3}N$/AlGaN/Si (111) with FWHM 0.57º. c) $Al_{0.62}Sc_{0.38}N$/GaN/Sapphire with FWHM 0.10º. d) $Al_{0.61}Sc_{0.39}N$ with FWHM 2.6º.

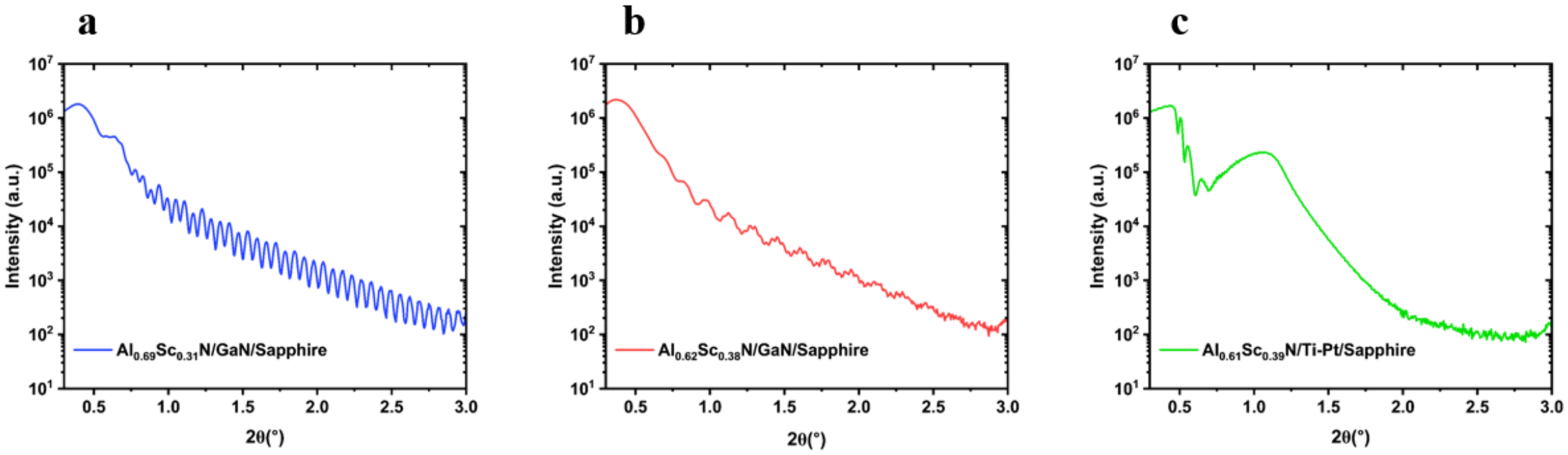

**Figure S4.** XRR of films grown by PVD, generating thickness of a.) 80nm; b) 200nm; c) 300nm.

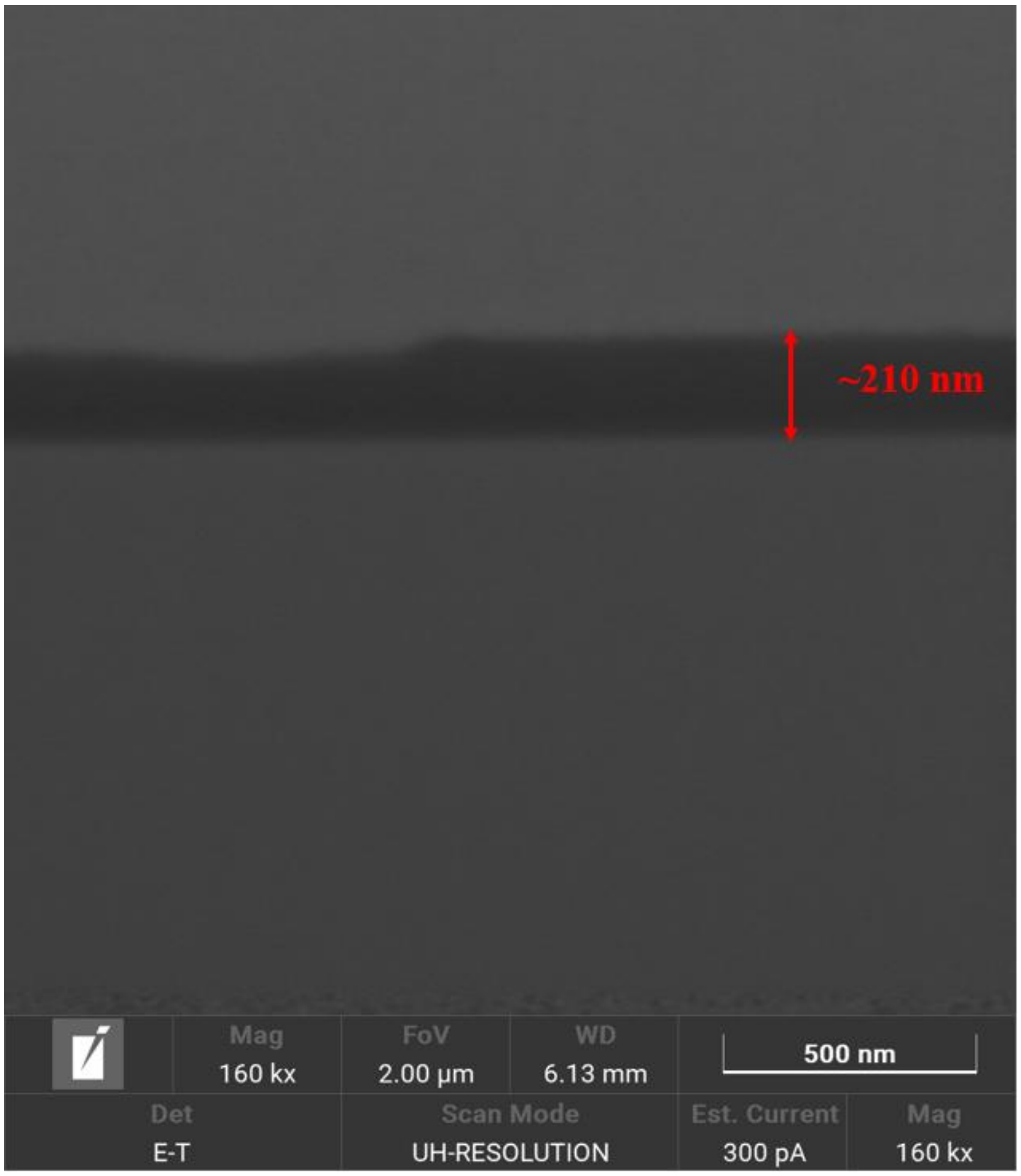

**Figure S5.** SEM cross-section images of $Al_{0.62}Sc_{0.38}N$/GaN/Sapphire

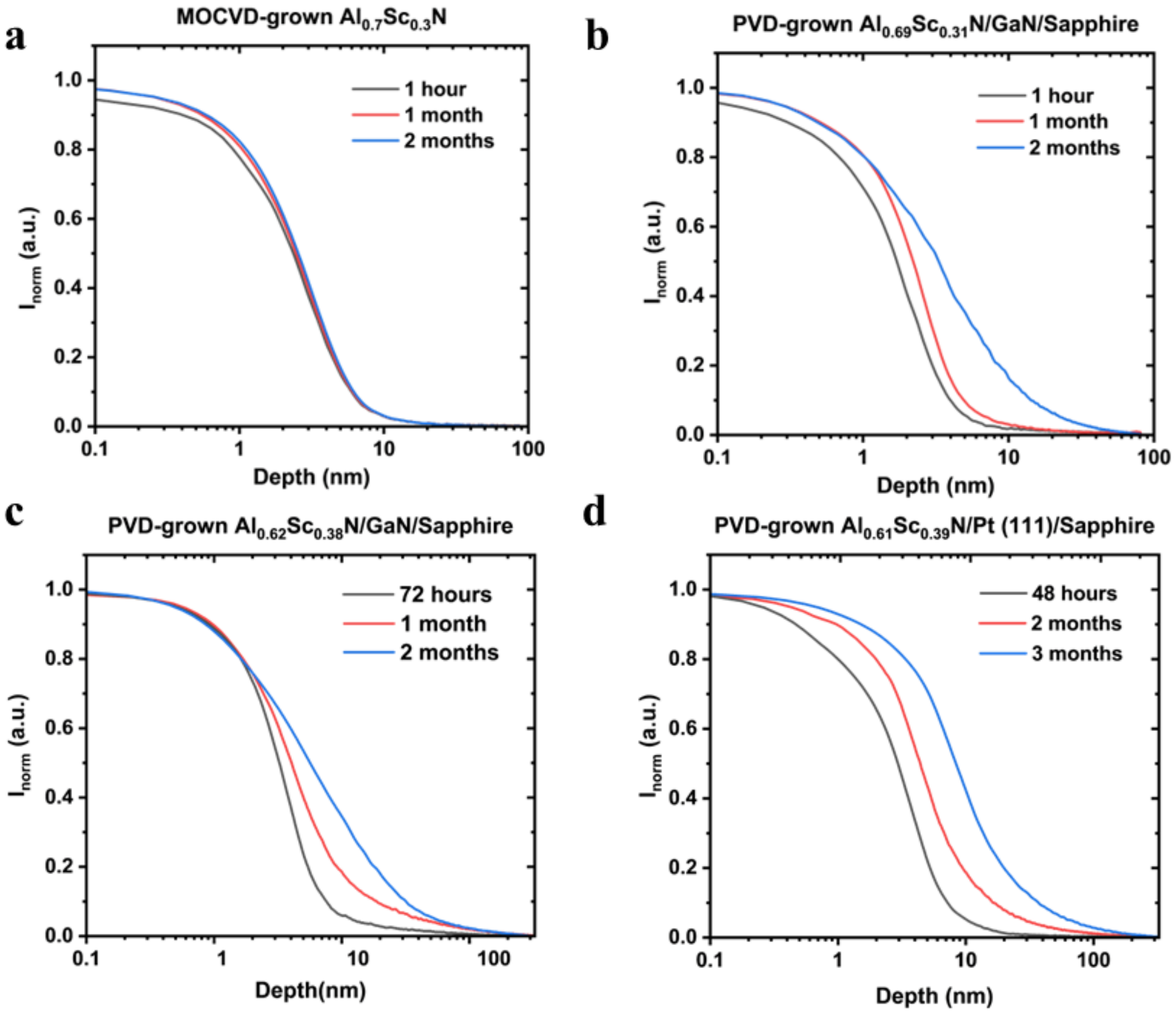

**Figure S6.** Normalized SIMS oxygen depth profiles across the entire film thickness after air exposure at room temperature for the durations indicated in the legends. Panels (a-d) correspond to the same samples shown in Figures 2a-d, respectively.

**Table S2.** AFM surface roughness (Rq) after capping-layer removal and 4 months of air exposure at RT. Values are averages of three 500 nm × 500 nm scans at different locations.

| **Conditions** | $Al_{0.7}Sc_{0.3}N$ **(MOCVD)** | $Al_{0.69}Sc_{0.31}N$ **(PVD)** | $Al_{0.62}Sc_{0.38}N$ **(PVD)** | $Al_{0.61}Sc_{0.39}N$ **(PVD)** |
| --- | --- | --- | --- | --- |
| **Template** | AlGaN/Si(111) | GaN/Sapphire | GaN/Sapphire | Pt/Sapphire |
| **As etched** | 0.56 nm | 0.65 nm | 0.85 nm | 3.01 nm |
| **After 4 months** | 0.45 nm | 0.68 nm | 0.74 nm | 2.80 nm |

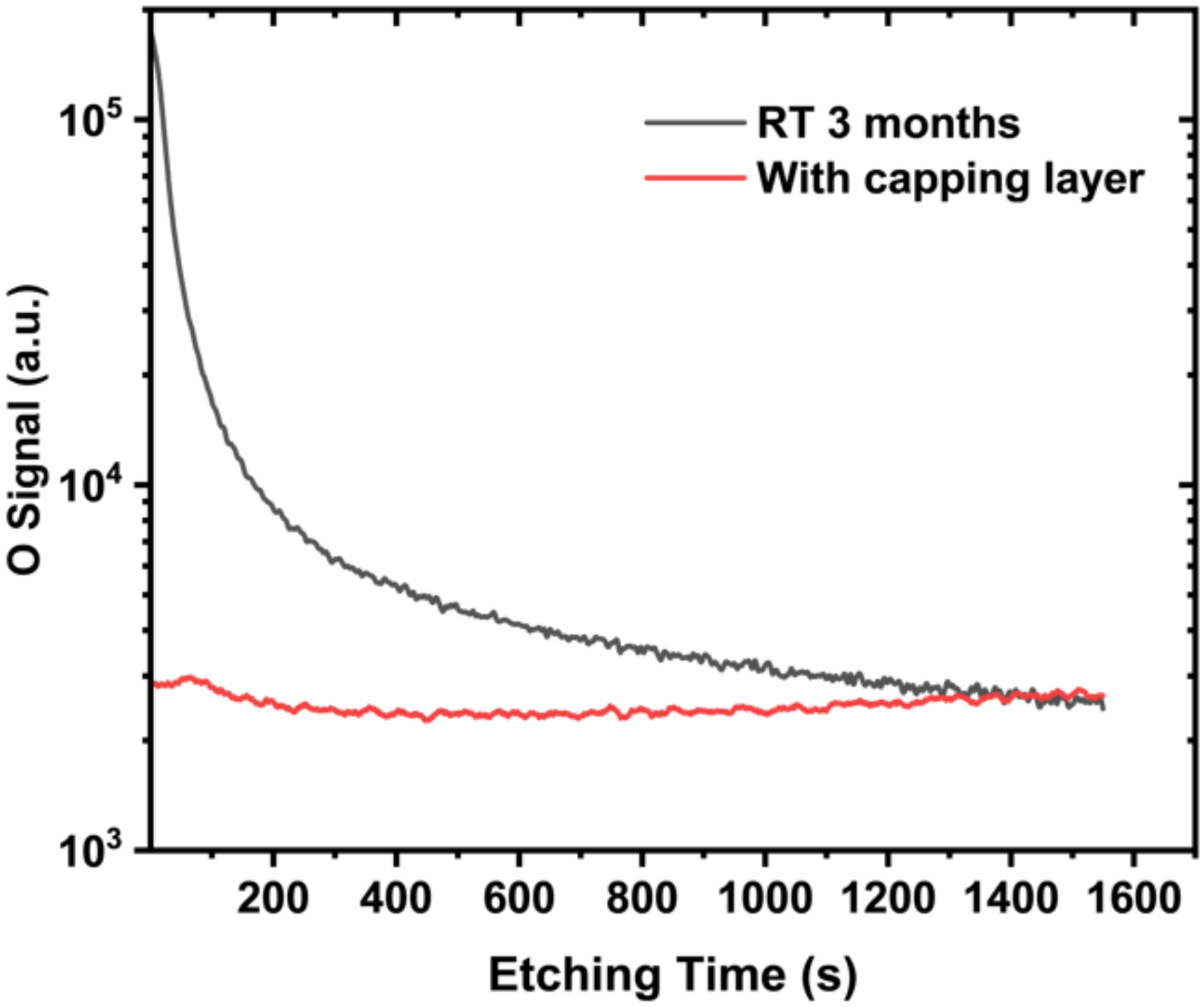

**Figure S7.** SIMS oxygen signal profiles of $Al_{0.61}Sc_{0.39}N$/Pt(111)/sapphire, comparing a baseline obtained by direct sputter depth profiling of the capped sample with the profile measured after 3 months of uncapped air exposure at room temperature.

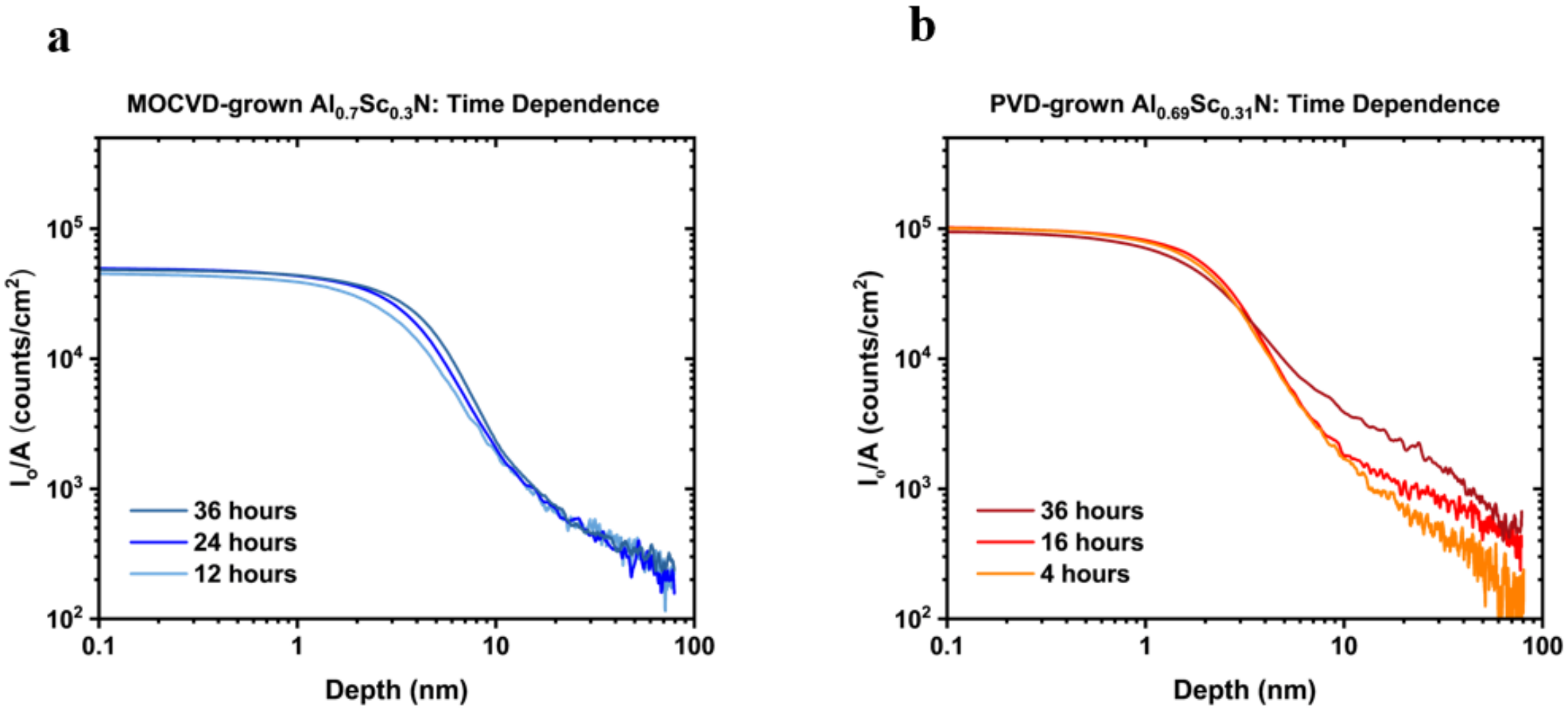

**Figure S8.** O SIMS signal of $Al_{0.7}Sc_{0.3}N$ and $Al_{0.69}Sc_{0.31}N$ annealed under 773 K with different durations. a) $Al_{0.7}Sc_{0.3}N$/AlGaN/Si(111) film grown by MOCVD; b) $Al_{0.69}Sc_{0.31}N$/GaN/Sapphire grown by PVD.

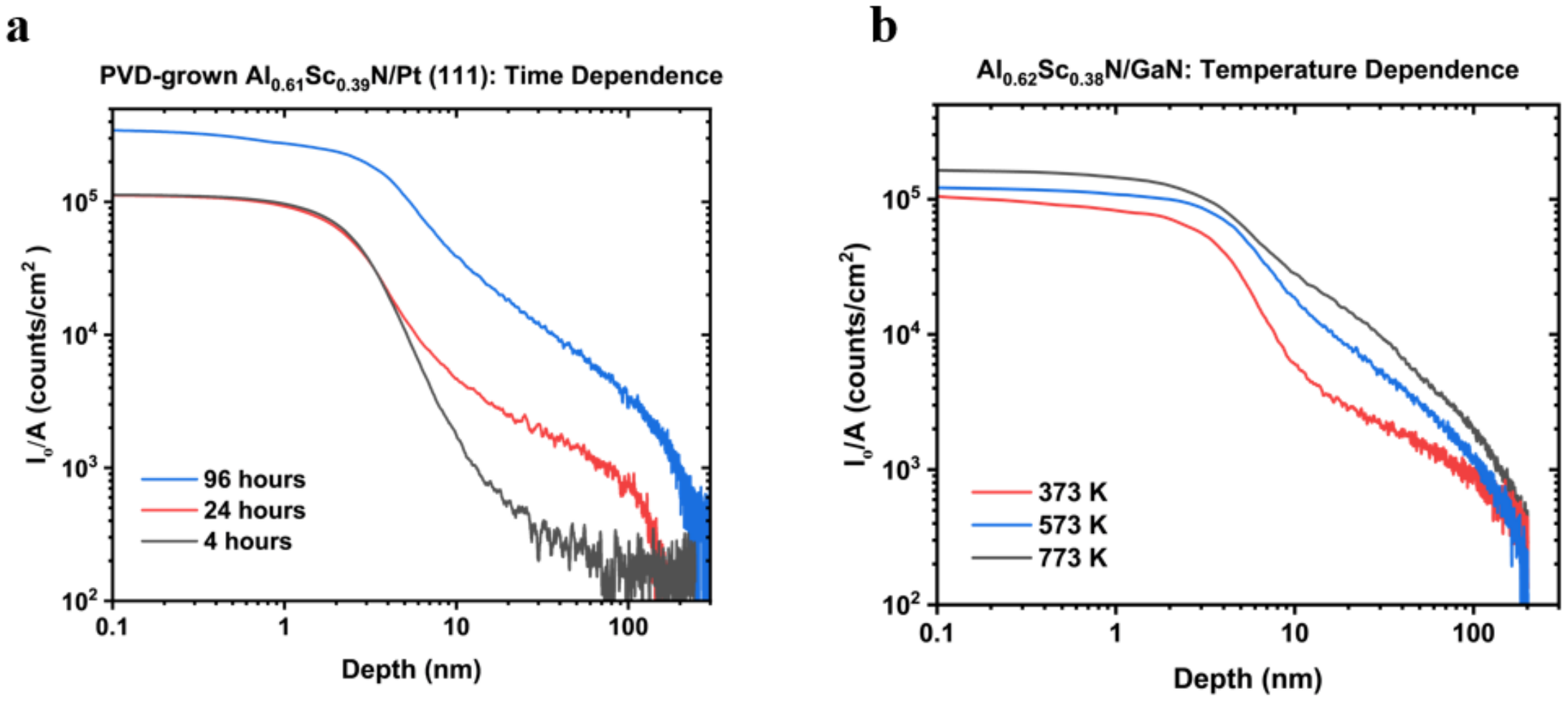

**Figure S9.** O SIMS signal of a) $Al_{0.61}Sc_{0.39}N$/ Pt(111)/ sapphire annealed under 773 K with different durations across the entire film thickness. b) $Al_{0.62}Sc_{0.38}N$/GaN/sapphire annealed under different temperatures for 48 hours.

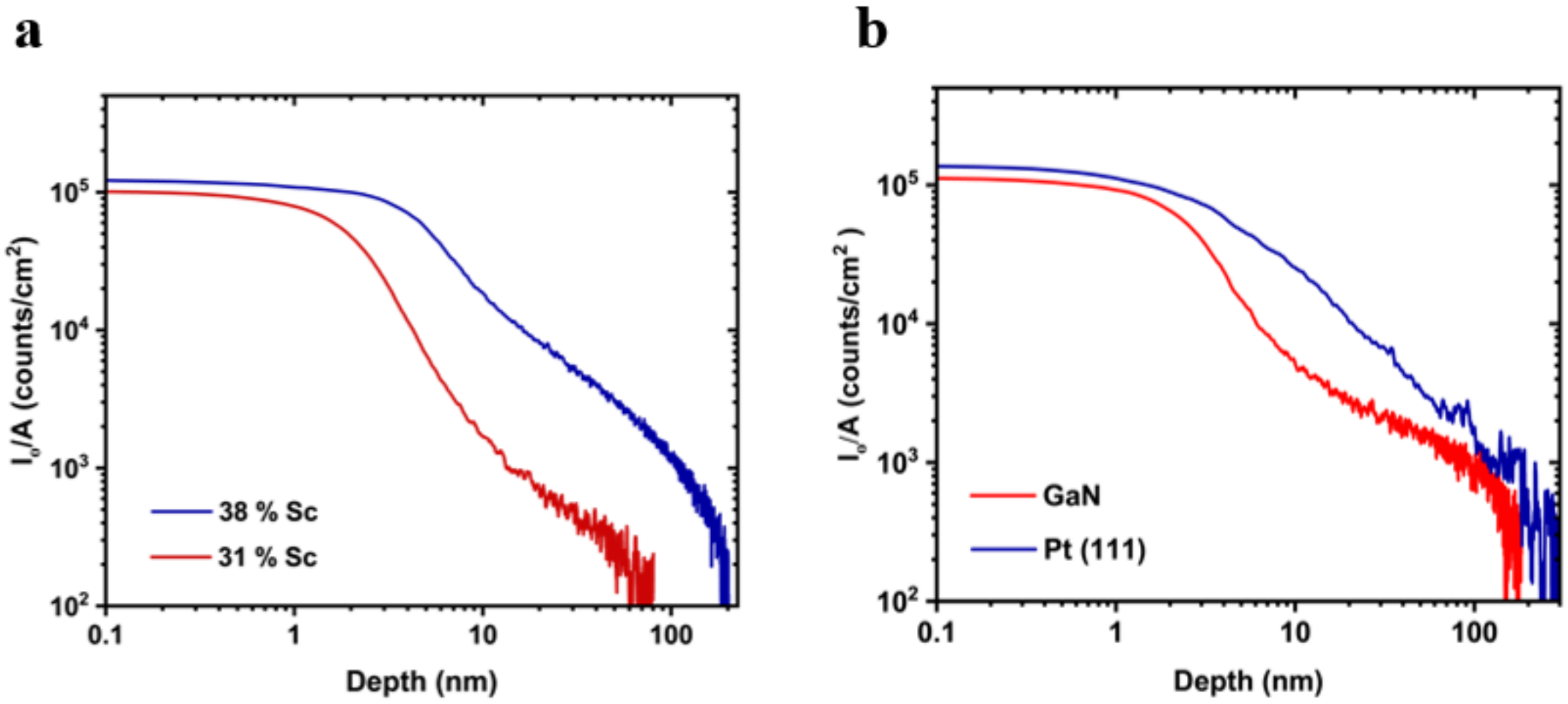

**Figure S10.** O SIMS signal of a) $Al_{1-x}Sc_xN/GaN$ with different Sc concentration annealed for 24 hours at 773 K. b) $Al_{1-x}Sc_xN$ with different growth template annealed for 48 hours 773 K

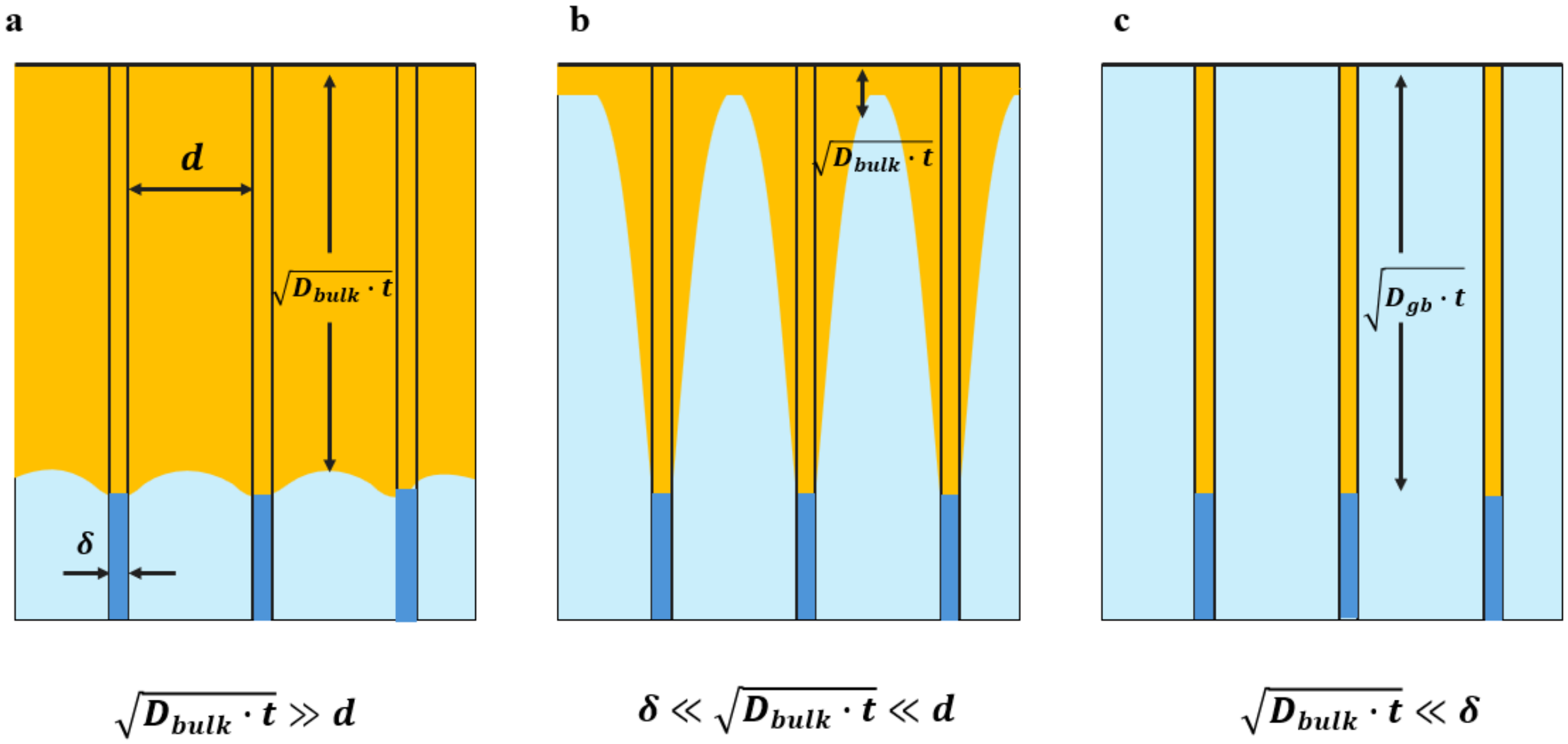

**Figure S11.** Schematic illustration of the Harrison diffusion regimes for grain boundary transport: a) Type A; b) Type B and c) Type C, where diffusion is predominantly confined to the grain boundaries. Here, $D_{bulk}$ and $D_{gb}$ denote the effective bulk and grain-boundary diffusion coefficients, respectively, $d$ is the average grain size, $\delta$ is the effective grain-boundary width, and $t$ is the diffusion time. Schematic adapted from De Souza and Martin.[1]

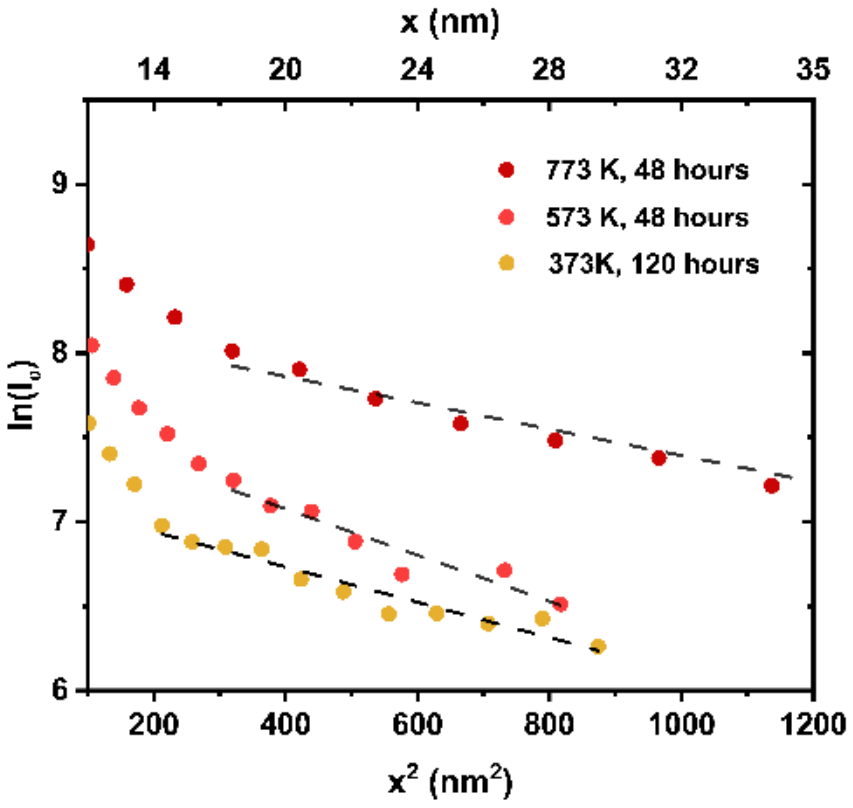

**Figure S12**. Oxygen SIMS depth profiles of $Al_{0.69}Sc_{0.31}N$/GaN/Sapphire plotted as $\ln(I_o)$-$x^2$ after annealing at 373 K for 120 h and at 573 and 773 K for 48 h. Dashed lines indicate linear fits to the selected tail regions.

**Table S3.** Summary of $D_{gb}$ under different annealing temperatures of $Al_{0.61}Sc_{0.39}N$/Pt(111)/Sapphire

| | 373K | 573K | 773K |
| --- | --- | --- | --- |
| $\boldsymbol{D_{gb_1}}$ **($cm^2$/s)** | $3.22×10^{-16}$ | $4.19×10^{-16}$ | $1.07×10^{-15}$ |
| $\boldsymbol{D_{gb_2}}$ **($cm^2$/s)** | $1.11×10^{-16}$ | $5.95×10^{-16}$ | $8.5 ×10^{-16}$ |
| $\boldsymbol{D_{gb_3}}$ **($cm^2$/s)** | $1.13×10^{-16}$ | $3.01×10^{-16}$ | $1.52×10^{-15}$ |
| **Average($cm^2$/s)** | $1.82×10^{-16}$ | $4.38×10^{-16}$ | $1.15×10^{-15}$ |

**Table S4.** Summary of $D_{gb}$ under different annealing temperatures of $Al_{0.62}Sc_{0.38}N$/GaN/Sapphire

| | **373K** | **573K** | **773K** |
|---|---|---|---|
| $\boldsymbol{D_{gb_1}}$ **($cm^2/s$)** | $1.81×10^{-16}$ | $2.76×10^{-16}$ | $3.52 ×10^{-16}$ |
| $\boldsymbol{D_{gb_2}}$**($cm^2/s$)** | $4.47×10^{-17}$ | $1.44×10^{-16}$ | $2.49×10^{-16}$ |
| $\boldsymbol{D_{gb_3}}$**($cm^2/s$)** | $1.16×10^{-16}$ | $1.4×10^{-16}$ | $3.86 ×10^{-16}$ |
| **Average($cm^2/s$)** | $1.14×10^{-16}$ | $1.87×10^{-16}$ | $3.29×10^{-16}$ |

**Table S5.** Summary of $D_{gb}$ under different annealing temperatures of $Al_{0.69}Sc_{0.31}N$/GaN/Sapphire

| | **373K** | **573K** | **773K** |
|---|---|---|---|
| $\boldsymbol{D_{gb_1}}$ **($cm^2$/s)** | $1.39×10^{-17}$ | $2.33×10^{-17}$ | $3.8×10^{-17}$ |
| $\boldsymbol{D_{gb_2}}$**($cm^2$/s)** | $2.68×10^{-17}$ | $1.06×10^{-17}$ | $1.88×10^{-17}$ |
| $\boldsymbol{D_{gb_3}}$**($cm^2$/s)** | $6.91×10^{-18}$ | $2.26×10^{-17}$ | $3.44×10^{-17}$ |
| **Average($cm^2$/s)** | $1.59×10^{-17}$ | $1.88×10^{-17}$ | $3.04×10^{-17}$ |

**Table S6.** Summary of $D_{gb_0}$ and $R^2$ of PVD-grown films

| Sample | $Al_{0.69}Sc_{0.31}N$/GaN/sapphire | $Al_{0.62}Sc_{0.38}N$/GaN/sapphire | $Al_{0.61}Sc_{0.39}N$/Pt(111)/sapphire |
| --- | --- | --- | --- |
| $D_{gb_0}$ ($cm^2/s$) | $4.70×10^{-17}$ | $7.68×10^{-16}$ | $5.06×10^{-15}$ |
| $R^2$ | 0.80 | 0.94 | 0.95 |

**References:**

(1) De Souza, R. A.; Martin, M. Probing diffusion kinetics with secondary ion mass spectrometry. *MRS bulletin* **2009**, *34* (12), 907-914.